\documentclass[11pt,a4paper]{article}
\usepackage[T1]{fontenc}
\usepackage[utf8]{inputenc}
\usepackage{lmodern}
\PassOptionsToPackage{hyperfootnotes=false}{hyperref}
\usepackage{jheppub}
\usepackage[all]{hypcap}
\usepackage{booktabs,tabularx,microtype}
\newcolumntype{Y}{>{\raggedright\arraybackslash}X}
\renewcommand{\afterTocSpace}{\medskip}
\renewcommand{\afterTocRuleSpace}{\medskip}
\hypersetup{
 pdftitle={Anomalous Maxwell--Cattaneo dynamics from effective theory and holography},
 pdfauthor={Yanyan Bu, Xiyang Sun},
 pdfsubject={Near-equilibrium anomalous charge transport with slowly relaxing currents},
 pdfkeywords={Holography and Hydrodynamics, Field Theory Hydrodynamics, Anomalies in Field and String Theories, AdS-CFT Correspondence}
}

\newcommand{\ii}{\mathrm i}
\newcommand{\dd}{\mathrm d}
\newcommand{\colvec}[2]{\begin{pmatrix}{#1}\\{#2}\end{pmatrix}}

\title{Anomalous Maxwell--Cattaneo dynamics from effective theory and holography}
\author{Yanyan Bu\textsuperscript{*} and Xiyang Sun\textsuperscript{*}%
\note[*]{The authors are listed in alphabetical order by surname. Both authors contributed equally
to this work and are co-first and co-corresponding authors.}}
\affiliation{School of Physics, Harbin Institute of Technology, Harbin 150001, China}
\emailAdd{yybu@hit.edu.cn}
\emailAdd{sunxiyang@hit.edu.cn}
\abstract{Maxwell--Cattaneo theory extends charge diffusion by treating the spatial
current as a dynamical variable with a finite relaxation time. The chiral
magnetic and chiral separation effects couple vector and axial density
fluctuations, giving rise to the chiral magnetic wave. We construct a linear
effective theory that incorporates both effects of the chiral anomaly into
longitudinal Maxwell--Cattaneo dynamics in a weak magnetic field. At finite
vector density and zero axial density, parity requires the dispersion of an
isolated vector current mode to be even in momentum. Reversible magnetic mixing
can split a degenerate vector--axial pair into gapped branches with opposite
slopes. Current relaxation first modifies the dispersion of the chiral
magnetic wave at cubic order in momentum. We test the theory
holographically in two probe DBI--Chern--Simons models. At large vector
density, the vector--axial model exhibits a single slow current mode,
whereas the left--right model exhibits a degenerate pair at zero momentum.
In the latter, magnetic drift can enhance the normalized vector--axial
spectral response even for splittings well below the damping rate.
In the weak-field, large-density limit, drift exactly cancels the quadratic suppression
from relaxation. The leading decrease is quartic in the ratio of frequency to relaxation rate.}

\begin{document}
\maketitle

\section{Introduction}
\label{sec:scope}

Fick's law describes diffusive charge transport by relating the spatial
charge current to the local density gradient. It assumes that the current
adjusts on a time scale much shorter than that of the density evolution.
When the two time scales become comparable, the adjustment of the current
must itself be described dynamically. Maxwell--Cattaneo (MC) theory does so by
treating the spatial current as an independent relaxing
variable~\cite{Jou2010,Romatschke2019}. Combined with charge conservation, the
simplest MC equation gives the telegrapher equation, which has a finite
characteristic speed and recovers diffusion at late times. Stability and relativistic
causality impose further conditions on the transport
coefficients~\cite{IsraelStewart1979,Hiscock1983}.

A microscopic basis for MC dynamics arises when the retarded current
correlator exhibits an isolated, slowly relaxing nonhydrodynamic pole. If
the pole remains well separated from the other nonhydrodynamic excitations
over the momentum range of interest, the slow mode can be retained alongside
the conserved density \cite{Grozdanov2019}. This separation allows one to
study frequencies comparable to the current relaxation rate while accounting
for faster excitations through local transport coefficients.

Holography illustrates how this separation can arise. In probe-brane models, slow
current relaxation accounts for both the Drude peak in the conductivity and the
appearance of zero sound~\cite{ChenLucas2017}. In a low-temperature regime of the
Gubser--Rocha model, the coupling of charge diffusion to a slow vector mode leads to
MC dynamics~\cite{LiuSunWu2024}. In a nonlinear bulk gauge theory, increasing the
charge density separates the first nonhydrodynamic pole from the higher
nonhydrodynamic modes~\cite{Ahn2025}. MC theory then describes both the low-lying
modes and the frequency-dependent conductivity. The regular part of the correlator
can also contribute to the current response~\cite{AmorettiRongen2026}.

The chiral anomaly induces nondissipative transport in a magnetic field. An axial
chemical potential drives a vector current through the chiral magnetic effect
(CME)~\cite{Kharzeev2008,Fukushima2008,Kharzeev2014}, while a vector chemical
potential induces an axial current through the chiral separation effect
(CSE)~\cite{Metlitski2005,SonSurowka2009,Landsteiner2016}.
A fluctuation of the vector density therefore induces an axial current along
the magnetic field. The divergence of this current changes the axial
density, which in turn drives a vector current. In the absence of axial
charge relaxation, this coupling gives rise to the gapless chiral magnetic
wave (CMW) \cite{Kharzeev2011}.

The equilibrium constraints on anomalous transport have been studied using
hydrodynamics, generating functionals and effective actions
\cite{Banerjee2012,Jensen2012,HLR2014}. Holographic studies have explored
the frequency dependence and nonlinear structure of anomalous transport
\cite{Yee2009,Rebhan2009,Gynther2010,Bu2019Strong,Fernandez2019},
including memory effects in the CME \cite{Bu2019Memory} and a cubic
correction to the CMW dispersion~\cite{Bu2019Cubic}. Anomalous-Viscous
Fluid Dynamics (AVFD) has been used to compare instantaneous and delayed CME responses \cite{Shi2018AVFD}.
In the fully delayed prescription, the relaxation equation applies to the entire
spatial current, including its anomalous contribution. The equilibrium CME and CSE relations leave open how
slowly relaxing currents couple to one another and how this coupling
affects the CMW and the response to external fields.

We construct a linear effective theory of anomalous MC dynamics near equilibrium. The
reference state is homogeneous, with finite vector density, zero axial density and a
weak external magnetic field. We focus on longitudinal fluctuations along the field
and neglect energy and momentum fluctuations in the probe limit. In the single-memory
regime, a relaxation equation for the vector transport current supplements the two
charge continuity equations. When the axial current also relaxes slowly, a second
relaxation equation is needed. We call this the two-memory regime. Both theories
recover ordinary anomalous hydrodynamics at frequencies well below the current
relaxation rates.

In this parity-invariant state, an isolated vector current mode has a
dispersion relation even in momentum. When both currents relax slowly, their opposite
parities allow a magnetic coupling between each current and the
gradient of the other. At equal relaxation rates it can give the
two gapped branches opposite slopes independent of the CMW speed. This transient \emph{magnetic drift} occurs for
perturbations about thermal equilibrium. It requires neither an electrically driven
steady state~\cite{Brattan2024} nor axial charge transfer to another
sector~\cite{MatsumotoTanaka2026}.

Even an isolated current mode can affect the CMW despite having no linear
term in its own dispersion. Current relaxation leaves the wave speed and
leading attenuation unchanged but modifies the dispersion at cubic order in momentum. To determine how strongly each mode contributes to a given
response, we couple the physical currents to external sources and compute
the pole residues of the retarded correlators.

We test the theory holographically in two probe Dirac--Born--Infeld (DBI)
models with a Chern--Simons term on Schwarzschild--AdS$_5$. The DBI action
retains the full nonlinear dependence on the radial electric field
associated with the finite charge density
\cite{Karch2007,Myers2007,Mas2009}, while the Chern--Simons term implements
the anomaly \cite{Yee2009,Rebhan2009}. In the vector--axial (VA) model,
separate DBI determinants govern the vector and axial gauge fields. At zero
magnetic field, the vector density modifies only the vector fluctuation
equations. In the left--right (LR) model, both chiral gauge fields
experience the same electric background. At large vector density, the VA
model has one slow current mode, whereas the LR model has a degenerate pair
at zero momentum. This difference persists even though the two models have
the same vector equation of state at zero magnetic field.

At large density the weak magnetic field preserves the separation
between the slow modes and the higher excitations. We determine the
effective parameters from static and homogeneous response functions, the
small-momentum dispersion of the gapped modes and selected mixed correlators.
We then predict the cubic CMW dispersion, the pole residues at other
momenta and the response over a separate range of real frequencies. In the LR model the difference between
the wave and drift velocities enters the cubic dispersion. The ratio of
the drift velocity to the wave speed controls the spectral enhancement.
We show analytically that this ratio approaches unity at large density. Magnetic drift then cancels the
leading low-frequency suppression of the mixed spectrum.

The remainder of this paper is organized as follows. In
section~\ref{sec:eft}, we construct the effective theory and derive its
collective modes and retarded correlators. In section~\ref{sec:holography},
we introduce the holographic models and compare their spectra and
correlators with the predictions of the effective theory. In
section~\ref{sec:discussion}, we discuss the physical implications and open
questions. The appendix gives details of the bulk equations, asymptotic
analysis and numerical tests.

\section{Effective theories for anomalous Maxwell--Cattaneo dynamics}
\label{sec:eft}
We extend Maxwell--Cattaneo theory to a chiral medium in which one or both
spatial currents relax slowly. We use parity and Onsager reciprocity to
constrain the magnetic couplings and derive their effects on collective modes
and current correlators.

\subsection{Dynamical variables, equations of motion and constitutive relations}
\label{sec:conventions}
Consider a chiral system such as a gas of massless Dirac fermions in an external
electromagnetic field. In terms of the left- and right-handed currents we define
\begin{equation}
J^\mu=J_L^\mu+J_R^\mu,\qquad
J_5^\mu=J_L^\mu-J_R^\mu .
\label{eq:chiralcurrents}
\end{equation}
The two currents couple to nondynamical vector and axial gauge potentials through
\begin{equation}
S_{\rm source}=\int \dd^4x\,
\big(a_\mu J^\mu+a_{5\mu}J_5^\mu\big).
\label{eq:sourceaction}
\end{equation}
The corresponding electric and magnetic fields are
\begin{equation}
\boldsymbol E=\boldsymbol\nabla a_t-\partial_t\boldsymbol a,\quad
\boldsymbol B=\boldsymbol\nabla\times\boldsymbol a
\ ;\qquad
\boldsymbol E_5=\boldsymbol\nabla a_{5t}-\partial_t\boldsymbol a_5,\quad
\boldsymbol B_5=\boldsymbol\nabla\times\boldsymbol a_5 .
\label{eq:externalfields}
\end{equation}
We use consistent currents with a conserved vector charge. Their Ward identities are
\begin{equation}
\partial_\mu J^\mu=0,\qquad
\partial_\mu J_5^\mu=\mathcal C\left(
\boldsymbol E\cdot\boldsymbol B+\frac13\boldsymbol E_5\cdot\boldsymbol B_5
\right).
\label{eq:generalwardVA}
\end{equation}
The sign of \(\mathcal C\) reflects our axial current convention. The factor
of one third follows from the vector-conserving prescription~\cite{Landsteiner2016,Bardeen1969}.

We perturb a homogeneous thermal state with finite vector density, zero axial density
and a weak uniform magnetic field \(B\) along \(z\). All other background fields
vanish. As in the probe limit of section~\ref{sec:holography}, we fix the
temperature and neglect energy and momentum fluctuations.

The potentials now denote temporal and longitudinal perturbations proportional
to \(e^{-\ii\omega t+\ii kz}\). The electric fields \(E,E_5\) are curl-free, so
Faraday's law leaves the magnetic field unchanged. For departures
\(\delta J^\mu,\delta J_5^\mu\) from equilibrium, \eqref{eq:generalwardVA} gives
\begin{equation}
\partial_t\delta J^0+\partial_z\delta J^z=0,\qquad
\partial_t\delta J_5^0+\partial_z\delta J_5^z=\mathcal C BE .
\label{eq:linearwardVA}
\end{equation}
The axial fields contribute to the anomaly only at quadratic order.

Ordinary anomalous hydrodynamics expresses the spatial currents in terms
of local chemical potentials and their gradients. Without perturbing sources, we separate the CME and CSE~\cite{SonSurowka2009,Landsteiner2016,Kharzeev2011}
from the transport currents,
\begin{equation}
\boldsymbol J=\mathcal C\mu_5\boldsymbol B+\boldsymbol{\mathcal J},
\qquad
\boldsymbol J_5=\mathcal C\mu\boldsymbol B+\boldsymbol{\mathcal J}_5 .
\label{eq:spatialcurrent}
\end{equation}
The corresponding charge densities are, to linear order,
\begin{equation}
J^0=\bar\rho+n,\quad n=\chi(\mu-\bar\mu)
\ ;\qquad
J_5^0=n_5,\quad n_5=\chi_5\mu_5,
\label{eq:thermodynamicdensities}
\end{equation}
where bars denote equilibrium values. The static susceptibilities are
\begin{equation}
\chi=\frac{\partial\bar\rho}{\partial\bar\mu},
\qquad
\chi_5=\frac{\partial\bar\rho_5}{\partial\bar\mu_5}.
\label{eq:chargesusceptibilities}
\end{equation}
The derivatives are taken at fixed temperature, magnetic field and chemical potential
of the other charge, before setting \(\bar\mu_5=\bar\rho_5=0\). Parity makes the mixed
static susceptibility vanish at zero momentum.

In ordinary diffusion the currents respond instantaneously to the electrochemical forces,
\begin{equation}
\boldsymbol{\mathcal J}=\sigma(\boldsymbol E-\boldsymbol\nabla\mu),
\qquad
\boldsymbol{\mathcal J}_5=\sigma_5(\boldsymbol E_5-\boldsymbol\nabla\mu_5).
\label{eq:instantaneouscurrents}
\end{equation}
This gives Fick's law at zero electric field and Ohm's law at uniform chemical
potentials. We subtract the singular conductivity from anomalous charge production
as in~\eqref{eq:kuboextraction}. The finite DC conductivities give the diffusion constants
\begin{equation}
D=\frac{\sigma}{\chi},\qquad D_5=\frac{\sigma_5}{\chi_5}.
\label{eq:einsteinrelations}
\end{equation}
At zero magnetic field a slowly relaxing vector current requires an initial value
independent of the density. The simplest Maxwell--Cattaneo equation is
\begin{equation}
(1+\tau\partial_t)\boldsymbol{\mathcal J}
=\sigma(\boldsymbol E-\boldsymbol\nabla\mu).
\label{eq:puremc}
\end{equation}
Taking its divergence at zero electric field and using charge conservation gives
the telegrapher equation
\begin{equation}
\tau\partial_t^2 n+\partial_t n=D\nabla^2n.
\label{eq:telegrapher}
\end{equation}
The coupled first-order equations for the density and current have characteristic
speed \(\sqrt{D/\tau}\) and recover diffusion at times much longer than \(\tau\).

The current overlaps with a slow mode but can also receive contributions from faster
excitations. Let \(\Delta_{\rm fast}\) be the distance from the origin to the
nearest omitted pole at zero momentum. Setting the speed of light to unity, we require
\begin{equation}
|\omega|,\ |k|,\ \tau^{-1}\ll\Delta_{\rm fast}.
\label{eq:counting}
\end{equation}
The separation must persist over the momenta of
interest~\cite{Grozdanov2019,Ahn2025,Gavassino2026EFT}. We resolve the slow pole by taking
\begin{equation}
\frac{\omega}{\Delta_{\rm fast}}\to0,\qquad
\frac{1}{\tau\Delta_{\rm fast}}\to0,\qquad
\omega\tau=O(1).
\label{eq:slowrelaxationlimit}
\end{equation}
We expand the response of faster modes but keep \((1-\ii\omega\tau)^{-1}\) intact.
Ordinary hydrodynamics further requires \(|\omega|\tau\ll1\). We treat higher time
derivatives perturbatively to avoid spurious roots. Spatial corrections can matter
even within~\eqref{eq:counting}~\cite{Ahn2025}.

Restoring the magnetic field, we denote the longitudinal transport currents by
\(\mathcal J=\mathcal J^z\) and \(\mathcal J_5=\mathcal J_5^z\). Their driving forces are
\begin{equation}
\mathcal E=E-\partial_z\mu,\qquad
\mathcal E_5=E_5-\partial_z\mu_5.
\label{eq:longitudinalforces}
\end{equation}
External sources add contact terms to the consistent currents~\cite{Landsteiner2016,Bardeen1969,BardeenZumino1984}.
Subtracting the equilibrium currents in~\eqref{eq:spatialcurrent} gives
\begin{equation}
\begin{array}{@{}l@{}l@{}}
\delta J^0=n+\mathcal C Ba_{5z},
&\qquad\qquad \delta J_5^0=n_5,\\[7pt]
\delta J^z=\mathcal C B\mu_5+\mathcal J-\mathcal C Ba_{5t},
&\qquad\qquad \delta J_5^z=\mathcal C B(\mu-\bar\mu)+\mathcal J_5 .
\end{array}
\label{eq:bzcontact}
\end{equation}
The vector density includes a contact term in addition to \(n\). We defer the
separately conserved electric polarization to section~\ref{sec:response}.
Inserting~\eqref{eq:bzcontact} into~\eqref{eq:linearwardVA} gives
\begin{equation}
\partial_t n+\partial_z\left(\frac{\mathcal C B}{\chi_5}n_5+\mathcal J\right)
=\mathcal C BE_5,\qquad
\partial_t n_5+\partial_z\left(\frac{\mathcal C B}{\chi}n+\mathcal J_5\right)
=\mathcal C BE .
\label{eq:sourcedcontinuity}
\end{equation}
The contacts generate the \(E_5\) source. For uniform \(a_{5z}(t)\),
the retarded solution \(n=-\mathcal C Ba_{5z}\) gives \(\delta J^0=0\)
as required by vector charge conservation.

If both currents relax slowly, we supplement~\eqref{eq:sourcedcontinuity} with two
evolution equations. To leading order in magnetic mixing we take
\begin{equation}
\begin{aligned}
(1+\tau\partial_t)\mathcal J+\tau\alpha B\partial_z\mathcal J_5
&=(\sigma+\tau\kappa\partial_t)\mathcal E
+\mathcal C B(\zeta-\tau\lambda\partial_t)\partial_z\mathcal E_5,\\[4pt]
(1+\tau_5\partial_t)\mathcal J_5+\tau_5\alpha_5 B\partial_z\mathcal J
&=(\sigma_5+\tau_5\kappa_5\partial_t)\mathcal E_5
+\mathcal C B(\zeta_5-\tau_5\lambda_5\partial_t)\partial_z\mathcal E .
\end{aligned}
\label{eq:extendedcurrentlaw}
\end{equation}
Under parity the spatial vector current is odd, while the spatial axial current and
the magnetic field are even. A spatial derivative reverses parity. Hence a gradient
of either current can drive the other through \(\alpha,\alpha_5\), but a term
linear in its own gradient is forbidden. Parity also allows gradients of the force in the
other channel. We keep their time derivatives because \(\omega\tau\) and
\(\omega\tau_5\) can be of order unity. The coefficients \(\lambda,\lambda_5\)
allow a regular contribution to the mixed conductivity, just as \(\kappa,\kappa_5\)
do for the diagonal conductivities.

For a uniform vector force, \eqref{eq:extendedcurrentlaw} gives
\begin{equation}
\mathcal J(\omega,0)=\left(\kappa+\frac{\Xi}{\Gamma-\ii \omega}\right)\mathcal E(\omega,0),
\qquad\text{with}\quad
\Gamma=\tau^{-1},\quad\Xi=\Gamma(\sigma-\kappa).
\label{eq:currentweightdefinition}
\end{equation}
The axial relaxation rate \(\Gamma_5\) and pole weight \(\Xi_5\) are defined
analogously. The pole contributes \(\Xi/\Gamma\) to the DC conductivity and the faster modes
contribute \(\kappa\). The derivative of the force allows \(\Xi\) to vary independently of \(\sigma\).

If only the vector current relaxes slowly, the axial current obeys a constitutive
relation. At the same order in magnetic mixing we take
\begin{equation}
(1+\tau\partial_t)\mathcal J
=(\sigma+\tau\kappa\partial_t)\mathcal E
+\mathcal C B(\zeta-\tau\lambda\partial_t)\partial_z\mathcal E_5,
\label{eq:singlevectorevolution}
\end{equation}
\begin{equation}
\mathcal J_5=\sigma_5\mathcal E_5-\eta\mathcal C B\partial_z\mathcal J
+\mathcal C B\zeta_5\partial_z\mathcal E .
\label{eq:singleaxiallaw}
\end{equation}
At finite momentum \(\eta\) transmits the vector pole to the axial current.
Section~\ref{sec:consistency} shows how rapid axial relaxation contributes
to \(\lambda\) in~\eqref{eq:singlevectorevolution}. Both theories share the
density equations~\eqref{eq:sourcedcontinuity}. We match each theory separately to
its microscopic model.

\subsection{Magnetic couplings and consistency conditions}
\label{sec:consistency}
We use Onsager--Casimir reciprocity to constrain the magnetic couplings, derive
the single-memory limit of~\eqref{eq:extendedcurrentlaw} for rapid axial
relaxation and then consider spatial corrections.

Both currents are odd under time reversal. Their correlators obey~\cite{Kovtun2012Response,Amoretti2023Reciprocity}
\begin{equation}
G^R_{J^zJ_5^z}(\omega,k;B)
=G^R_{J_5^zJ^z}(\omega,-k;-B).
\label{eq:onsagerphysicalresponse}
\end{equation}
A rotation by \(\pi\) about a transverse axis reverses both \(B\) and \(k\)
and changes the sign of both currents. The mixed correlators therefore
coincide at the same field and momentum.

To apply this symmetry to the current equations we must account for charge
redistribution. We define the transport conductivity at prescribed forces by
\begin{equation}
\begin{pmatrix}\mathcal J\\ \mathcal J_5\end{pmatrix}
=\boldsymbol{\sigma}_{\rm tr}(\omega,k)
\begin{pmatrix}\mathcal E\\ \mathcal E_5\end{pmatrix}.
\label{eq:solvedcurrents}
\end{equation}
The physical conductivity also includes charge redistribution and the contact
terms in~\eqref{eq:bzcontact}. For temporal sources \(\boldsymbol a_t=(a_t,a_{5t})^T\)
alone, the forces are \(\ii k(\boldsymbol a_t-\delta\boldsymbol\mu)\), with
\(\delta\boldsymbol\mu=(\mu-\bar\mu,\mu_5)^T\). Inserting~\eqref{eq:solvedcurrents}
into~\eqref{eq:sourcedcontinuity} gives
\begin{equation}
K(\delta\boldsymbol\mu-\boldsymbol a_t)
=\ii\omega\boldsymbol\chi\,\boldsymbol a_t,\qquad
K=-\ii\omega\boldsymbol\chi
+\ii k\mathcal C B\begin{pmatrix}0&1\\1&0\end{pmatrix}
+k^2\boldsymbol\sigma_{\rm tr},
\label{eq:chemicaldensityoperator}
\end{equation}
where \(\boldsymbol\chi=\operatorname{diag}(\chi,\chi_5)\).
By~\eqref{eq:linearwardVA} and~\eqref{eq:bzcontact}, both mixed spatial
correlators contain the contact term \(-\mathcal C B\omega/k\), which cancels
in their difference. For temporal sources the density variations are
\(\boldsymbol\chi\,\delta\boldsymbol\mu\). Thus~\eqref{eq:chemicaldensityoperator} gives
\begin{equation}
\begin{aligned}
G^R_{J^zJ_5^z}-G^R_{J_5^zJ^z}
&=\frac{\omega^2}{k^2}
\left(G^R_{J^0J_5^0}-G^R_{J_5^0J^0}\right)
=-\frac{\ii \omega^3\chi\chi_5}{k^2}
\left[(K^{-1})_{12}-(K^{-1})_{21}\right]\\
&=\frac{\ii \omega^3\chi\chi_5}{\det K}
\left[(\boldsymbol\sigma_{\rm tr})_{12}
-(\boldsymbol\sigma_{\rm tr})_{21}\right].
\end{aligned}
\label{eq:onsagerbridge}
\end{equation}
The symmetric anomaly term in \(K\) cancels in the last step. Away from poles
at nonzero frequency and momentum, reciprocity thus requires a symmetric
\(\boldsymbol\sigma_{\rm tr}\).

For two slow currents, \eqref{eq:extendedcurrentlaw} gives
\(\boldsymbol{\sigma}_{\rm tr}=M^{-1}N\), with
\begin{equation}
M=\begin{pmatrix}
1-\ii \omega\tau&\ii k\tau\alpha B\\
\ii k\tau_5\alpha_5 B&1-\ii \omega\tau_5
\end{pmatrix},\quad
N=\begin{pmatrix}
\sigma-\ii \omega\tau\kappa&\ii k\mathcal C B(\zeta+\ii\omega\tau\lambda)\\
\ii k\mathcal C B(\zeta_5+\ii\omega\tau_5\lambda_5)&\sigma_5-\ii \omega\tau_5\kappa_5
\end{pmatrix} .
\label{eq:reciprocitynumerators}
\end{equation}
Equating the mixed entries of \(M^{-1}N\) and comparing the quadratic,
constant and linear terms in frequency after clearing denominators gives
\begin{equation}
\lambda_5=\lambda,\qquad
\mathcal C(\zeta-\zeta_5)=\tau\alpha\sigma_5-\tau_5\alpha_5\sigma,\quad
\mathcal C\big[\Gamma(\zeta+\lambda)-\Gamma_5(\zeta_5+\lambda)\big]
=\alpha\kappa_5-\alpha_5\kappa .
\label{eq:generalreciprocity}
\end{equation}
For given diagonal conductivities and relaxation rates, we can take
\(\alpha,\zeta,\lambda\) as the three independent magnetic couplings. Using
\eqref{eq:currentweightdefinition}, we find
\begin{equation}
\alpha_5=\frac{\alpha\Xi_5+(\Gamma_5-\Gamma)
[\alpha\kappa_5-\mathcal C\Gamma(\zeta+\lambda)]}{\Xi},
\qquad
\zeta_5=\zeta-\frac{\tau\alpha\sigma_5-\tau_5\alpha_5\sigma}{\mathcal C}.
\label{eq:commonmixedcoefficient}
\end{equation}
At equal rates the first relation gives \(\alpha\Xi_5=\alpha_5\Xi\)
even in the presence of force gradients.

For one slow current we insert~\eqref{eq:singlevectorevolution} into
\eqref{eq:singleaxiallaw} and equate the mixed conductivities,
\begin{equation}
\zeta-\tau\lambda\partial_t
=\zeta_5(1+\tau\partial_t)-\eta(\sigma+\tau\kappa\partial_t).
\label{eq:singlemixedresponse}
\end{equation}
Matching the constant and derivative terms yields
\begin{equation}
\zeta=\zeta_5-\eta\sigma=-\eta(\sigma-\kappa)-\lambda,\qquad
\zeta_5=\eta\kappa-\lambda .
\label{eq:singlememoryreciprocity}
\end{equation}
The transport conductivity matrix then has components
\begin{equation}
\begin{gathered}
(\boldsymbol\sigma_{\rm tr})_{11}
=\kappa+\frac{\Xi}{\Gamma-\ii \omega},
\qquad
(\boldsymbol\sigma_{\rm tr})_{22}
=\sigma_5-\ii k\eta\mathcal C B(\boldsymbol\sigma_{\rm tr})_{12},\\[5pt]
(\boldsymbol\sigma_{\rm tr})_{12}=(\boldsymbol\sigma_{\rm tr})_{21}
=-\ii k\mathcal C B\left(\lambda+\frac{\eta\Xi}{\Gamma-\ii \omega}\right).
\end{gathered}
\label{eq:singlecorekernel}
\end{equation}
Here \(\eta\) fixes the mixed pole residue and \(\lambda\) the regular part.

To derive the single-memory limit, take
\(|\omega|\sim\Gamma\ll\Gamma_5\ll\Delta_{\rm fast}\). Superscripts \((2)\)
and \((1)\) distinguish two- and single-memory coefficients. The retarded
solution of the axial equation in~\eqref{eq:extendedcurrentlaw} is
\begin{equation}
\mathcal J_5=\frac{1}{1+\tau_5\partial_t}
\left[(\sigma_5+\tau_5\kappa_5\partial_t)\mathcal E_5
-\tau_5\alpha_5 B\partial_z\mathcal J
+\mathcal C B(\zeta_5^{(2)}-\tau_5\lambda^{(2)}\partial_t)\partial_z\mathcal E\right].
\label{eq:fastcurrentretarded}
\end{equation}
Inserting this into the vector equation to first order in \(B\partial_z\) gives
\begin{equation}
(1+\tau\partial_t)\mathcal J
=(\sigma+\tau\kappa\partial_t)\mathcal E
+B\left[\mathcal C(\zeta^{(2)}-\tau\lambda^{(2)}\partial_t)
-\tau\alpha\frac{\sigma_5+\tau_5\kappa_5\partial_t}{1+\tau_5\partial_t}\right]\partial_z\mathcal E_5 .
\label{eq:substitutedvector}
\end{equation}
Dividing by the vector relaxation operator and using~\eqref{eq:commonmixedcoefficient}
to separate the poles, we obtain
\begin{equation}
\lim_{k\to0}\frac{(\boldsymbol\sigma_{\rm tr})_{12}}{-\ii k\mathcal C B}
=\lambda^{(2)}
+\frac{1}{\mathcal C(\Gamma_5-\Gamma)}
\left(\frac{\alpha_5\Xi}{\Gamma-\ii\omega}
-\frac{\alpha\Xi_5}{\Gamma_5-\ii\omega}\right).
\label{eq:fastresponses}
\end{equation}
On the vector relaxation scale the axial pole contributes a local term at
leading order. Matching to~\eqref{eq:singlecorekernel} gives
\begin{equation}
\eta=\frac{\alpha_5}{\mathcal C(\Gamma_5-\Gamma)},\qquad
\lambda^{(1)}=\lambda^{(2)}
-\frac{\alpha(\sigma_5-\kappa_5)}{\mathcal C(\Gamma_5-\Gamma)} .
\label{eq:fastaxialmatching}
\end{equation}

To isolate the vector pole in the axial equation, we add
\(\tau_5\alpha_5 B\partial_z/[\tau(\Gamma_5-\Gamma)]\) times the vector equation.
The coefficient of \(\mathcal J\) now contains the axial relaxation operator,
which cancels when we solve for \(\mathcal J_5\),
\begin{equation}
\mathcal J_5=\frac{\sigma_5+\tau_5\kappa_5\partial_t}{1+\tau_5\partial_t}\mathcal E_5
-\eta\mathcal C B\partial_z(\mathcal J-\kappa\mathcal E)
-\mathcal C B\left[\lambda^{(2)}
+\frac{\lambda^{(1)}-\lambda^{(2)}}{1+\tau_5\partial_t}\right]\partial_z\mathcal E .
\label{eq:resolveaxial}
\end{equation}
For \(|\omega|\tau_5\ll1\) we keep the leading regular term in each channel.
Multiplying the reduced response~\eqref{eq:fastresponses} by \(1-\ii\omega\tau\)
restores the time derivative of the force gradient in~\eqref{eq:singlevectorevolution}.
Together with~\eqref{eq:resolveaxial} this gives~\eqref{eq:singleaxiallaw} and
\begin{equation}
\zeta^{(1)}=\zeta^{(2)}-\frac{\tau\alpha\sigma_5}{\mathcal C},
\qquad
\zeta_5^{(1)}=\zeta_5^{(2)}+\frac{\tau_5}{\tau}\eta\sigma .
\label{eq:reducedforcegradients}
\end{equation}
These coefficients satisfy~\eqref{eq:singlememoryreciprocity}. Both densities
remain dynamical, but only the vector current requires an independent initial value.

For bounded \(\alpha\) and \(\sigma_5-\kappa_5\), the induced
\(\lambda^{(1)}-\lambda^{(2)}\) is \(O(\tau_5)\). Its frequency dependence
in~\eqref{eq:resolveaxial} starts at \(O(\omega\tau_5^2)\). The diagonal axial
response already receives a correction at first order in \(\tau_5\),
\begin{equation}
\Delta\mathcal J_5=-\tau_5(\sigma_5-\kappa_5)\partial_t\mathcal E_5 .
\label{eq:extraaxial}
\end{equation}
Section~\ref{sec:response} relates this term to the choice of electric polarization.

Spatial gradients can modify both relaxation rates and static susceptibilities.
To isolate the first effect we rewrite~\eqref{eq:extendedcurrentlaw} at \(B=0\) as
\begin{equation}
(\partial_t+\Gamma)(\mathcal J-\kappa\mathcal E)=\Xi\mathcal E .
\label{eq:barepolelaw}
\end{equation}
A second spatial derivative of the relaxing part of the current, as in a
Guyer--Krumhansl extension~\cite{GuyerKrumhansl1966}, corresponds to the replacement
\begin{equation}
\Gamma-\ii \omega\ \longrightarrow\ \gamma(k)-\ii \omega,
\qquad\text{with}\qquad
\gamma(k)=\Gamma+\frac12\gamma''(0)k^2+O(k^4).
\label{eq:spatialrateexpansion}
\end{equation}
We hold \(\Xi=\Gamma(\sigma-\kappa)\) fixed. Replacing every \(\tau\)
in~\eqref{eq:extendedcurrentlaw} by \(1/\gamma(k)\) at fixed DC coefficients
would also change the pole weight, an independent correction.

For two slow currents the prescription applies to each relaxing component.
Unequal spatial corrections can require additional reciprocal source terms at
order \(Bk^3\). With one slow current, \eqref{eq:singlememoryreciprocity} gives
to first order in magnetic mixing
\begin{equation}
\left[\gamma(k)-\ii \omega\right]
(\mathcal J-\kappa\mathcal E+\ii k\lambda\mathcal C B\mathcal E_5)
=\Xi(\mathcal E-\ii k\eta\mathcal C B\mathcal E_5).
\label{eq:physicalcurrentforcing}
\end{equation}
This keeps the regular terms outside the pole. A mixed derivative such as
\(B\partial_t\partial_z\mathcal J_5\) is subleading if it carries a microscopic
time scale. At zero momentum the diagonal coefficients are even in \(B\)
by rotational symmetry, as in~\eqref{eq:ob2gapdecomposition}.

Static gradients change the chemical potentials at fixed densities and thus
modify the CME and CSE. To leading order we replace~\eqref{eq:thermodynamicdensities} by
\begin{equation}
n=\chi(k)\delta\mu=(\chi+\chi_2k^2)\delta\mu,\qquad
n_5=\chi_5(k)\delta\mu_5=(\chi_5+\chi_{5,2}k^2)\delta\mu_5 .
\label{eq:intrinsicgrad}
\end{equation}
Here \(\delta\mu=\mu-\bar\mu\) and \(\delta\mu_5=\mu_5\). The same potentials
enter the anomalous currents and the forces. A mixed static susceptibility
vanishes since parity makes it odd in momentum and reciprocity together
with interchange of the static variations makes it even. We subtract
electric polarization from the static response in~\eqref{eq:staticsubtraction}.

\subsection{Collective modes and the hydrodynamic limit}
\label{sec:poles}
We switch off the sources at fixed \(B\), initially taking momentum-independent
susceptibilities and relaxation rates. For two slow currents,
\eqref{eq:sourcedcontinuity} and~\eqref{eq:extendedcurrentlaw} give the following eigenvalue
problem with \(M,N\) defined in~\eqref{eq:reciprocitynumerators},
\begin{equation}
\begin{pmatrix}
-\ii \omega\mathbf1+\ii k\mathcal C B
\begin{pmatrix}0&\chi_5^{-1}\\ \chi^{-1}&0\end{pmatrix}
&\ii k\mathbf1\\[5pt]
\ii kN\boldsymbol\chi^{-1}&M
\end{pmatrix}
\begin{pmatrix}n\\n_5\\\mathcal J\\\mathcal J_5\end{pmatrix}=0 .
\label{eq:completeMCmatrix}
\end{equation}
For one slow current, \eqref{eq:singleaxiallaw} eliminates \(\mathcal J_5\),
leaving \(n,n_5,\mathcal J\). At zero momentum both densities are conserved,
and each dynamical current contributes a gapped mode with frequency
\(-\ii\Gamma\) or \(-\ii\Gamma_5\).

Eliminating the currents gives \(K\boldsymbol\chi^{-1}(n,n_5)^T=0\)
by~\eqref{eq:chemicaldensityoperator}. Restoring the current determinant gives
the full characteristic equation
\begin{equation}
P_J(\omega,k)\,\frac{\det K(\omega,k)}{\chi\chi_5}=0,
\label{eq:extendedmodecondition}
\end{equation}
where the current determinant, divided by the corresponding relaxation times, is
\begin{equation}
P_J=
\begin{cases}
(\Gamma-\ii \omega)(\Gamma_5-\ii \omega)+\alpha\alpha_5B^2k^2,
&\text{two slow currents},\\[3pt]
\Gamma-\ii \omega,
&\text{one slow current}.
\end{cases}
\label{eq:currentdeterminant}
\end{equation}
Here \(P_J\) cancels the denominators introduced by eliminating the currents.
Only the product in~\eqref{eq:extendedmodecondition} includes density feedback.

At long wavelengths and frequencies well below the relaxation rates,
\eqref{eq:extendedcurrentlaw} and~\eqref{eq:singlevectorevolution}--\eqref{eq:singleaxiallaw}
reduce to~\eqref{eq:instantaneouscurrents} at leading order. The density equations become
\begin{equation}
\partial_t n-D\partial_z^2n+\frac{\mathcal C B}{\chi_5}\partial_z n_5=0,
\qquad
\partial_t n_5-D_5\partial_z^2n_5+\frac{\mathcal C B}{\chi}\partial_z n=0 .
\label{eq:cmwdensityequations}
\end{equation}
The two eigenfrequencies are
\begin{equation}
\omega_\pm=-\frac{\ii }{2}(D+D_5)k^2
\pm\sqrt{v^2k^2-\frac14(D-D_5)^2k^4},
\qquad v=\frac{\mathcal C B}{\sqrt{\chi\chi_5}} .
\label{eq:eftuniformcmw}
\end{equation}
At \(B=0\) the two charges diffuse independently. At fixed nonzero \(B\), both
\eqref{eq:eftuniformcmw} and the density branches of~\eqref{eq:extendedmodecondition}
give the gapless CMW,
\begin{equation}
\omega_\pm=\pm vk-\frac{\ii }{2}(D+D_5)k^2+O(k^3).
\label{eq:generalcmwexpansion}
\end{equation}
The CME and CSE thus turn diffusion into counterpropagating waves. The signs
label the branches by continuity of their eigenvectors through \(k=0\). Current
relaxation first modifies this dispersion at cubic order, as shown in~\eqref{eq:cubiccmw}.

To follow the gapped modes we start with one slow current at \(B=0\).
Using~\eqref{eq:singlecorekernel} in~\eqref{eq:extendedmodecondition} gives
\begin{equation}
(-\ii \omega+D_5k^2)\left[
-\ii \omega(\Gamma-\ii \omega)+\frac{k^2}{\chi}(\Gamma\sigma-\ii \omega\kappa)
\right]=0 .
\label{eq:vectorcurrentkernel}
\end{equation}
The first factor describes axial diffusion. The second extends the vector
telegrapher equation~\eqref{eq:telegrapher} to include the regular conductivity
\(\kappa\). Its gapped root is
\begin{equation}
\omega_g=-\ii \Gamma+\ii \frac{\sigma-\kappa}{\chi}k^2+O(k^4).
\label{eq:singlememorygap}
\end{equation}
Parity keeps the isolated dispersion even in momentum at finite \(B\).
Equation~\eqref{eq:singlememorygap} still holds with the coefficients of the
magnetized state. Near the pole, charge conservation gives
\(n=\ii k\mathcal J/\Gamma+O(k^3)\). The induced axial current is of order
\(Bk\) and the axial density of order \(Bk^2\), so neither feeds back at order \(k^2\).

With two slow currents, magnetic mixing enters at order \(Bk\), ahead of the
\(k^2\) shift from charge redistribution. Near degeneracy we keep the mixing
in~\eqref{eq:currentdeterminant} and initially neglect the diagonal shifts,
\begin{equation}
\omega_{g,\pm}=-\frac{\ii }{2}(\Gamma+\Gamma_5)
\pm\sqrt{\alpha\alpha_5B^2k^2-\frac{(\Gamma-\Gamma_5)^2}{4}} .
\label{eq:gappedsecondorderblock}
\end{equation}
For positive \(\alpha\alpha_5\), mixing brings the damping rates closer.
The modes acquire opposite real frequencies once \(\sqrt{\alpha\alpha_5}|Bk|\)
exceeds half the rate difference, up to the diagonal corrections
in~\eqref{eq:gappeddiagonalrates}. At fixed unequal rates the full
equation~\eqref{eq:extendedmodecondition} gives
\begin{equation}
\begin{aligned}
\omega_g&=-\ii \Gamma+\ii \left[
\frac{\sigma-\kappa}{\chi}
+\frac{\alpha\alpha_5B^2}{\Gamma-\Gamma_5}
\right]k^2+O(k^4),\\[4pt]
\omega_{g,5}&=-\ii \Gamma_5+\ii \left[
\frac{\sigma_5-\kappa_5}{\chi_5}
+\frac{\alpha\alpha_5B^2}{\Gamma_5-\Gamma}
\right]k^2+O(k^4).
\end{aligned}
\label{eq:nondegeneraterates}
\end{equation}
In each bracket the first term comes from the induced chemical potential
gradient and the second from expanding the square root in~\eqref{eq:gappedsecondorderblock}.
As the rates approach each other, the frequencies vary continuously but the
momentum range of this expansion shrinks to zero.

At equal rates we follow each current eigenvector through \(k=0\).
Equations~\eqref{eq:gappedsecondorderblock} and~\eqref{eq:commonmixedcoefficient} give
\begin{equation}
\omega_{g,\pm}=-\ii\Gamma\pm u(B)k+O(k^2),
\qquad
u(B)=\alpha B\sqrt{\frac{\Xi_5}{\Xi}}
=\alpha_5 B\sqrt{\frac{\Xi}{\Xi_5}} .
\label{eq:degenerateslopes}
\end{equation}
Parity exchanges the branches, allowing a linear term in each dispersion.
Unlike the CMW speed~\eqref{eq:eftuniformcmw}, the drift velocity depends on
an independent transport coefficient. For positive pole weights,
\eqref{eq:commonmixedcoefficient} makes the mixing symmetric in the basis
\(\mathcal J/\sqrt{\Xi},\,\mathcal J_5/\sqrt{\Xi_5}\).

Consider a broad current pulse with initially unperturbed densities.
The induced density gradients enter only at second order in spatial derivatives.
To first order the combinations
\(\mathcal J_\pm=\mathcal J/\sqrt{\Xi}\pm\mathcal J_5/\sqrt{\Xi_5}\) obey
\begin{equation}
(\partial_t+\Gamma\pm u(B)\partial_z)\mathcal J_\pm=0
\quad\Rightarrow\quad
\mathcal J_\pm(t,z)=e^{-\Gamma t}\mathcal J_\pm(0,z\mp u(B)t).
\label{eq:currentpulse}
\end{equation}
Magnetic drift translates the two components without changing their decay
rate. The mixing is thus reversible at this order, even if the distance
\(|u(B)|/\Gamma\) travelled in one relaxation time is much smaller than the pulse width.

With the additional exchange symmetry of the LR model in section~\ref{sec:holography},
the susceptibilities and transport coefficients are equal in both channels.
The left-handed \((+)\) and right-handed \((-)\) combinations~\eqref{eq:chiralcurrents}
then decouple in~\eqref{eq:extendedcurrentlaw}. Their transport conductivities are
\begin{equation}
\sigma_{{\rm tr},\pm}=
\frac{\Gamma\sigma-\ii\omega\kappa
\pm\ii k\mathcal C B(\Gamma\zeta+\ii\omega\lambda)}
{\Gamma-\ii\omega\pm\ii ku(B)},\qquad u(B)=\alpha B .
\label{eq:chiralsigmapoles}
\end{equation}
Magnetic mixing also changes the pole residues. At the shifted pole the
numerator is \(\Xi(1\mp 2\ii k\mathcal C B\eta_{\rm pair})+O(k^2)\), where
\begin{equation}
\eta_{\rm pair}=\frac{\alpha\kappa-\mathcal C\Gamma(\zeta+\lambda)}
{2\mathcal C\Xi}.
\label{eq:lrgradientdefinition}
\end{equation}
At fixed \(\alpha,\lambda\), \(\eta_{\rm pair}\) can replace \(\zeta\).
The mixed transport conductivity is half the difference between the two
eigenvalues in~\eqref{eq:chiralsigmapoles}. Expanding to first order in \(k\) at fixed
\(\omega\) and using~\eqref{eq:currentweightdefinition} gives
\begin{equation}
\mathcal M(\omega)\equiv\lim_{k\to0}
\frac{(\boldsymbol\sigma_{\rm tr})_{12}}{-\ii k\mathcal C B}
=\frac{\Xi u(B)}{\mathcal C B(\Gamma-\ii\omega)^2}
+\frac{2\Xi\eta_{\rm pair}}{\Gamma-\ii\omega}+\lambda .
\label{eq:LR-laurent}
\end{equation}
Magnetic drift produces the double pole, the residue gradient gives the
simple pole and \(\lambda\) gives the regular part. We use these frequency
dependences to separate the three contributions in section~\ref{sec:smallbkqnm}.

In this basis \(P_J\) is the product of the denominators in~\eqref{eq:chiralsigmapoles}.
Clearing them in the two density equations reduces~\eqref{eq:extendedmodecondition}
to \(P_+P_-=0\), with
\begin{equation}
P_\pm=(-\ii\omega\pm\ii vk)(\Gamma-\ii\omega\pm\ii u(B)k)
+\frac{k^2}{\chi}\big[\Gamma\sigma-\ii\omega\kappa
\pm\ii k\mathcal C B(\Gamma\zeta+\ii\omega\lambda)\big].
\label{eq:chiralpolynomials}
\end{equation}
Each chirality has a CMW branch~\eqref{eq:generalcmwexpansion} and a gapped branch,
\begin{equation}
\omega_{g,\pm}=-\ii\Gamma\pm u(B)k+\ii\frac{\sigma-\kappa}{\chi}k^2+O(k^3).
\label{eq:chiralbranches}
\end{equation}

The fully delayed variant of AVFD~\cite{Shi2018AVFD} fixes the drift by
applying the relaxation equation to the entire spatial current. With exchange
symmetry and no sources, the vector equation is
\((1+\tau\partial_t)\delta J^z=vn_5-D_{\rm AVFD}\partial_z n\), where \(D_{\rm AVFD}\)
multiplies the density gradient. Subtracting the CME current and using axial
charge conservation gives
\begin{equation}
(1+\tau\partial_t)\mathcal J-\tau v\partial_z\mathcal J_5
=-(D_{\rm AVFD}-\tau v^2)\partial_z n .
\label{eq:delayedcmelimit}
\end{equation}
This fixes \(u(B)=-v\) and requires \(D=D_{\rm AVFD}-\tau v^2>0\).
To compare responses one must also match the source couplings.

We now include the spatial correction~\eqref{eq:spatialrateexpansion}. For a
single slow current, combining it with the density feedback
in~\eqref{eq:singlememorygap} gives
\begin{equation}
-\operatorname{Im}\omega_g(k)
=\Gamma+\left[\frac12\gamma''(0)-\frac{\sigma-\kappa}{\chi}\right]k^2+O(k^4).
\label{eq:dampingfeedback}
\end{equation}
Even at \(B=0\), the coefficient of \(-\partial_z^2\mathcal J\) in the
source-free current equation is \(\gamma''(0)/2+\kappa/\chi\), since charge
conservation implies \(\partial_t\mathcal E=\partial_z^2\mathcal J/\chi\).
The measured damping instead gives the combination in~\eqref{eq:dampingfeedback},
which we invert in~\eqref{eq:extractrate}.

For two slow currents these corrections apply to the diagonal terms in
\eqref{eq:nondegeneraterates} and~\eqref{eq:chiralbranches}. They compete with
mixing when \(B\) scales as \(k\) and the rate difference as \(k^2\) in thermal
units. In~\eqref{eq:gappedsecondorderblock} we then replace
\begin{equation}
\Gamma\longrightarrow\gamma(k)-\frac{\Xi}{\Gamma\chi}k^2,
\qquad
\Gamma_5\longrightarrow\gamma_5(k)-\frac{\Xi_5}{\Gamma_5\chi_5}k^2 .
\label{eq:gappeddiagonalrates}
\end{equation}
Using these rates in the current equations would count charge redistribution twice.
Its \(O(Bk^3)\) correction to the mixing can matter near a pole collision.

Finally, we isolate the effect of current relaxation on the CMW. For \(vk>0\) we write
\begin{equation}
\operatorname{Re}\omega_+=vk+A_3k^3+O(k^5),\quad
A_3=A_3^{\rm hyd}+\Delta A_3,\quad
A_3^{\rm hyd}=-\frac{(D-D_5)^2}{8v}.
\label{eq:cubicdefinition}
\end{equation}
The hydrodynamic term follows from~\eqref{eq:eftuniformcmw} at fixed nonzero
field and requires \(|D-D_5||k|\ll2|v|\). To find the remaining contribution
we expand~\eqref{eq:reciprocitynumerators} or~\eqref{eq:singlecorekernel} along
\(\omega_+=vk+O(k^2)\) in~\eqref{eq:extendedmodecondition}. Equating the \(k^4\)
coefficient of \(\det K\) to zero gives, for local thermodynamics,
\begin{equation}
\frac{\Delta A_3^{\rm MC}}{v}=
\begin{cases}
\displaystyle
\frac{\sigma-\kappa}{2\chi\Gamma}
+\frac{\sigma_5-\kappa_5}{2\chi_5\Gamma_5}
+\zeta-\frac{\tau\alpha\sigma_5}{\mathcal C},
&\text{two slow currents},\\[9pt]
\displaystyle
\frac{\sigma-\kappa}{2\chi\Gamma}
-\eta(\sigma-\kappa)-\lambda,
&\text{one slow current}.
\end{cases}
\label{eq:cubiccmw}
\end{equation}
The first two terms for two slow currents, or just the first for one, come
from the frequency dependence of the diagonal conductivities. The other terms
come from the mixed conductivity at first order in momentum. Thus even an isolated slow current without
magnetic drift can affect the CMW.

The factor \(k^2\) in front of \(\boldsymbol\sigma_{\rm tr}\)
in~\eqref{eq:chemicaldensityoperator} delays the effect of~\eqref{eq:spatialrateexpansion}
and of mixed time and space derivatives until order \(k^4\). The static
gradients~\eqref{eq:intrinsicgrad} modify the CME and CSE directly. Expanding
\(v\) in~\eqref{eq:eftuniformcmw} therefore adds
\begin{equation}
\delta A_3^{\rm stat}
=-\frac{v}{2}\left(\frac{\chi_2}{\chi}+\frac{\chi_{5,2}}{\chi_5}\right).
\label{eq:cubicstatic}
\end{equation}
Thus \(\Delta A_3=\Delta A_3^{\rm MC}+\delta A_3^{\rm stat}\) in~\eqref{eq:cubicdefinition},
with the static term fixed by~\eqref{eq:staticsubtraction}.
With exchange symmetry \(A_3^{\rm hyd}=0\). Expanding the left-handed
equation about \(\omega=vk\) gives
\begin{equation}
-\ii\omega\chi(k)+\ii\mathcal C Bk+k^2\sigma_{{\rm tr},+}=0
\quad\Rightarrow\quad
A_3=-\frac{\ii}{\chi}
\left[(\partial_k+v\partial_\omega)\sigma_{{\rm tr},+}\right]_{\omega=k=0}
-\frac{v\chi_2}{\chi}.
\label{eq:lrcubicresponse}
\end{equation}
Assigning the regular diagonal slopes to electric polarization and
using~\eqref{eq:LR-laurent} along the leading CMW dispersion gives
\begin{equation}
A_3=\frac{\sigma-\kappa}{\chi}
\left[\frac{v-u(B)}{\Gamma}-2\mathcal C B\,\eta_{\rm pair}\right]
-v\lambda-\frac{v\chi_2}{\chi}.
\label{eq:LR-cubic}
\end{equation}
The velocity difference arises because the relaxing current samples the wave
at frequency \(\omega-u(B)k\) in~\eqref{eq:chiralsigmapoles}. The local
term \(-v\lambda\) is already contained in \(\zeta\) in~\eqref{eq:cubiccmw}
through~\eqref{eq:lrgradientdefinition}.

\subsection{Retarded response and transport coefficients}
\label{sec:response}
Section~\ref{sec:poles} determines the pole positions. The residues also depend
on how the currents couple to the sources. With~\eqref{eq:sourceaction} we use the convention
\begin{equation}
\begin{gathered}
\delta H(t)=-\int\dd^3x\,a_B(t,\boldsymbol x)O_B(t,\boldsymbol x),
\qquad
\delta\langle O_A(x)\rangle=-\int\dd^4y\,G^R_{AB}(x-y)a_B(y),\\
G^R_{AB}(x-y)=-\ii\theta(x^0-y^0)\langle[O_A(x),O_B(y)]\rangle
+\text{local contact terms}.
\end{gathered}
\label{eq:linearresponseconvention}
\end{equation}
The contact terms account for explicit source dependence of the currents.
We order the operators as \((J^0,J_5^0,J^z,J_5^z)\) and their sources as
\((a_t,a_{5t},a_z,a_{5z})\).

We group the two currents as \(\delta\boldsymbol J^\mu=(\delta J^\mu,\delta J_5^\mu)^T\)
for \(\mu=0,z\). For temporal sources alone, \(\delta\boldsymbol J^0=-G\boldsymbol a_t\)
defines the physical density block \(G\). Before adding electric polarization,
\eqref{eq:chemicaldensityoperator} and~\eqref{eq:bzcontact} give the response \(G_{\rm sub}\),
\begin{equation}
\delta\boldsymbol\mu=(\mathbf1+\ii \omega K^{-1}\boldsymbol\chi)\boldsymbol a_t
\quad\Rightarrow\quad
G_{\rm sub}=-\boldsymbol\chi-\ii \omega\boldsymbol\chi K^{-1}\boldsymbol\chi .
\label{eq:reduceddensityresponse}
\end{equation}
As in~\eqref{eq:extendedmodecondition}, \(K\) contains the transport conductivity
of~\eqref{eq:reciprocitynumerators} or~\eqref{eq:singlecorekernel}. At nonzero
momentum the electric fields are \(\ii k\boldsymbol a_\parallel\), with
\(\boldsymbol a_\parallel=\boldsymbol a_t+(\omega/k)(a_z,a_{5z})^T\).
Restoring the contact term in~\eqref{eq:bzcontact} and applying~\eqref{eq:linearwardVA} gives
\begin{equation}
\delta\boldsymbol J^0=-G\boldsymbol a_\parallel
+\mathcal C B\begin{pmatrix}a_{5z}\\0\end{pmatrix},
\qquad
\delta\boldsymbol J^z=\frac{\omega}{k}\delta\boldsymbol J^0
+\mathcal C B\begin{pmatrix}0\\a_t+(\omega/k)a_z\end{pmatrix}.
\label{eq:wardconstruction}
\end{equation}
Reading off the four source coefficients according to~\eqref{eq:linearresponseconvention},
we obtain
\begin{equation}
\boldsymbol G^R=
\begin{pmatrix}
G&
\displaystyle\frac{\omega}{k}G
-\mathcal C B\begin{pmatrix}0&1\\0&0\end{pmatrix}\\[6pt]
\displaystyle\frac{\omega}{k}G
-\mathcal C B\begin{pmatrix}0&0\\1&0\end{pmatrix}&
\displaystyle\frac{\omega^2}{k^2}G
-\frac{\mathcal C B\omega}{k}\begin{pmatrix}0&1\\1&0\end{pmatrix}
\end{pmatrix}.
\label{eq:fullphysicalresponse}
\end{equation}
The two mixed spatial responses share the anomaly contact in~\eqref{eq:onsagerbridge}.
We take \(k\to0\) after cancelling the inverse powers of \(k\) within each block.

Faster excitations can induce local electric polarization through the source functional
\begin{equation}
\Delta W[a]=\frac12\int \dd^4x\,
\left(cE^2+c_5E_5^2\right).
\label{eq:polarizationsourcefunctional}
\end{equation}
The induced density \(-c\partial_z E\) and current \(c\partial_t E\) obey charge
conservation identically and add no pole. Including both channels, the
density block in~\eqref{eq:fullphysicalresponse} is
\begin{equation}
G=G_{\rm sub}-k^2\operatorname{diag}(c,c_5).
\label{eq:analyticpolarization}
\end{equation}
The spatial block acquires \(-\omega^2\operatorname{diag}(c,c_5)\) even at
zero momentum. Using~\eqref{eq:intrinsicgrad} in~\eqref{eq:reduceddensityresponse}
before adding polarization gives the static relations
\begin{equation}
\chi_2=\left.\partial_{k^2}[-G^R_{J^0J^0}(0,k)]\right|_{k=0}-c,
\qquad
\chi_{5,2}=\left.\partial_{k^2}[-G^R_{J_5^0J_5^0}(0,k)]\right|_{k=0}-c_5 .
\label{eq:staticsubtraction}
\end{equation}
A finite electric counterterm shifts the static slope and the subtraction
equally. Using the entire slope would count polarization twice.

The physical conductivity relates spatial currents to the applied electric fields.
With vanishing temporal sources, \eqref{eq:linearresponseconvention} gives
\begin{equation}
\begin{pmatrix}
G^R_{J^zJ^z}&G^R_{J^zJ_5^z}\\
G^R_{J_5^zJ^z}&G^R_{J_5^zJ_5^z}
\end{pmatrix}
=-\ii \omega\boldsymbol\sigma(\omega,k).
\label{eq:spatialconductivity}
\end{equation}
The diagonal entries of \(\boldsymbol\sigma\) are \(\sigma(\omega,k)\) and
\(\sigma_5(\omega,k)\). A uniform vector electric field produces axial charge at a rate
\(\mathcal C BE\) by~\eqref{eq:sourcedcontinuity}. Integrating from the remote past
gives \(n_5(\omega)=\ii\mathcal C BE(\omega)/(\omega+\ii0^+)\). Adding the induced CME
current and polarization to~\eqref{eq:currentweightdefinition} yields
\begin{equation}
\sigma(\omega,0)
=(\boldsymbol\sigma_{\rm tr})_{11}(\omega,0)
+\frac{\ii (\mathcal C B)^2}{\chi_5(\omega+\ii 0^+)}
-\ii \omega c+\cdots .
\label{eq:subtractedopticalresponse}
\end{equation}
The \(+\ii0^+\) prescription takes the boundary value from the upper half-plane.
The pole persists because current relaxation cannot damp a uniform axial
charge. The CSE gives the same pole in the axial channel with \(\chi_5\)
replaced by \(\chi\). The ordered Kubo limits are
\begin{equation}
\chi=-\lim_{k\to0}G^R_{J^0J^0}(0,k),
\qquad
\sigma=\lim_{\omega\to0}\left[
\sigma(\omega,0)-\frac{\ii (\mathcal C B)^2}{\chi_5(\omega+\ii 0^+)}
\right].
\label{eq:kuboextraction}
\end{equation}
We take the static limit first for \(\chi\). For \(\sigma\) we set \(k=0\)
and subtract the charge-production pole before taking the DC limit.

Polarization leaves the residues of \(G\) unchanged. At a simple zero \(\omega_*\) of \(\det K\)
where \(K\) is regular, we expand \(K^{-1}=\operatorname{adj}K/\det K\)
in~\eqref{eq:reduceddensityresponse} to obtain
\begin{equation}
\operatorname{Res}_{\omega_*}G
=-\ii\omega_*\left.
\frac{\boldsymbol\chi\,(\operatorname{adj}K)\,\boldsymbol\chi}
{\partial_\omega\det K}\right|_{\omega_*}.
\label{eq:fullretardedmatrix}
\end{equation}
Equation~\eqref{eq:fullphysicalresponse} fixes the other residues. They are
invariant under analytic, invertible changes of variables if sources and
physical currents are transformed consistently. At \(k=0\) the conductivity
residues give the weights in~\eqref{eq:currentweightdefinition}~\cite{AmorettiRongen2026},
\begin{equation}
\Xi=-\ii \operatorname{Res}_{\omega=-\ii \Gamma}\sigma(\omega,0),
\qquad
\Xi_5=-\ii \operatorname{Res}_{\omega=-\ii \Gamma_5}\sigma_5(\omega,0).
\label{eq:conductivitypoleweights}
\end{equation}
The axial formula applies only for a slow axial current. The weights have
mass dimension two. By~\eqref{eq:spatialconductivity}, the current correlator
residues carry an additional factor \(-\ii\omega_*\).

For the split pair~\eqref{eq:degenerateslopes}, projecting onto the combinations
in~\eqref{eq:currentpulse} and taking \(k\to0\) at fixed magnetic mixing gives
\begin{equation}
\lim_{k\to0}\operatorname{Res}_{\omega_{g,\pm}(k)}
\boldsymbol\sigma(\omega,k)
=\frac{\ii }{2}
\begin{pmatrix}
\Xi&\pm\sqrt{\Xi\Xi_5}\\
\pm\sqrt{\Xi\Xi_5}&\Xi_5
\end{pmatrix}.
\label{eq:branchconductivityresidues}
\end{equation}
Each branch carries half of each diagonal residue. The mixed residues cancel
in the sum. Only this sum of matrices is unique when the poles coincide.
With exchange symmetry, projecting~\eqref{eq:analyticpolarization}
onto \((n\pm n_5)/\sqrt{2}\) and using~\eqref{eq:reduceddensityresponse}
and~\eqref{eq:chiralsigmapoles} gives
\begin{equation}
G_\pm=-\chi-ck^2-\ii\omega\chi\,
\frac{\Gamma-\ii\omega\pm\ii u(B)k}{P_\pm},
\qquad G_{12}=\frac{G_+-G_-}{2}.
\label{eq:chiraldensityresponse}
\end{equation}
Each \(P_\pm\) in~\eqref{eq:chiralpolynomials} gives one density pole and one
current pole. The common polarization term cancels in the difference.

For the finite-momentum comparisons in section~\ref{sec:holography} we specify
terms of order \(B^2k^2\) left open by the leading theory. With one slow
current we couple the axial current through \(\eta\) only to the gradient of
the relaxing part of the vector current in~\eqref{eq:physicalcurrentforcing}.
By~\eqref{eq:singlememoryreciprocity} this adds
\(-\eta\lambda(\mathcal C B)^2\partial_z^2\mathcal E_5\) to~\eqref{eq:singleaxiallaw},
where \(\lambda\) is the single-memory coefficient. The result is
\begin{equation}
\boldsymbol\sigma_{\rm tr}
=\begin{pmatrix}
\kappa&-\ii k\lambda\mathcal C B\\
-\ii k\lambda\mathcal C B&\sigma_5
\end{pmatrix}
+\frac{\Xi}{\gamma(k)-\ii \omega}
\begin{pmatrix}
1&-\ii k\eta\mathcal C B\\
-\ii k\eta\mathcal C B&-\eta^2\mathcal C^2B^2k^2
\end{pmatrix}.
\label{eq:singlematchedkernel}
\end{equation}
For two exchange-symmetric currents we use the finite-momentum extension
\begin{equation}
\sigma_{{\rm tr},\pm}
=\kappa\mp\ii k\mathcal C B\lambda+\frac{\Xi(1\mp \ii k\eta_{\rm pair}\mathcal C B)^2}
{\gamma(k)-\ii \omega\pm \ii ku(B)} .
\label{eq:chiralfinite}
\end{equation}
One factor in the squared numerator describes how the force excites the mode
and the other how the mode contributes to the current. This reproduces~\eqref{eq:chiralsigmapoles}
through first order in \(k\) away from the pole. We omit independent quadratic
weight corrections and use \(\gamma(k)\) only in pole denominators. See
\eqref{eq:positivitydomain} for stability.

To detect magnetic drift even when the splitting is unresolved, we study the
spectral response of the vector current to a spatially varying axial source,
\begin{equation}
F_\chi(\omega)=
\lim_{k\to0}\frac{-\operatorname{Im}G^R_{J^zJ_5^z}(\omega,k;B)}
{\mathcal C Bk(D+D_5)},
\qquad \omega>0 .
\label{eq:normalizedchiralresponse}
\end{equation}
In~\eqref{eq:branchconductivityresidues} and~\eqref{eq:degenerateslopes} both
the mixed residues and velocities change sign between branches. Their products
therefore add in the double pole of~\eqref{eq:LR-laurent}.

We take \(k\to0\) at fixed positive frequency. The leading term
\(\mathcal C Bk/\omega\) in the mixed density correlator~\eqref{eq:reduceddensityresponse}
cancels the anomaly contact in~\eqref{eq:fullphysicalresponse}. The factor
\(\omega^2/k^2\) converts the cubic term in the density response into a linear term
in the spatial correlator,
\begin{equation}
\lim_{k\to0}\frac{G^R_{J^zJ_5^z}}{\mathcal C Bk}
=\frac{v^2}{\omega}
-\ii \left[\frac{(\boldsymbol\sigma_{\rm tr})_{11}(\omega,0)}{\chi}
+\frac{(\boldsymbol\sigma_{\rm tr})_{22}(\omega,0)}{\chi_5}\right]
-\omega\lim_{k\to0}\frac{(\boldsymbol\sigma_{\rm tr})_{12}(\omega,k)}{-\ii k\mathcal C B}.
\label{eq:hydrochiralbaseline}
\end{equation}
In ordinary anomalous hydrodynamics \eqref{eq:instantaneouscurrents} gives
constant diagonal and vanishing mixed transport conductivities. The imaginary part
of~\eqref{eq:hydrochiralbaseline} is then \(-(D+D_5)\), so \(F_\chi=1\).
For exchange-symmetric channels the regular term in~\eqref{eq:LR-laurent}
adds \(-\omega\lambda\). It affects \(A_3\) in~\eqref{eq:LR-cubic} but does
not enter \(F_\chi\) directly.

For one slow current we insert~\eqref{eq:singlecorekernel} into~\eqref{eq:hydrochiralbaseline}
and expand the regular part to obtain
\begin{equation}
\lim_{k\to0}\frac{G^R_{J^zJ_5^z}}{\mathcal C Bk}
=\frac{v^2}{\omega}
-\ii \left(\frac{\kappa}{\chi}+D_5\right)
-\frac{\Xi(\ii /\chi+\omega\eta)}{\Gamma-\ii \omega}
-\omega\lambda+O(\omega^2).
\label{eq:realmixedresponse}
\end{equation}
Here \(\lambda\) enters only the real part at this order. The pole term
proportional to \(\eta\) can modify \(F_\chi\) even without magnetic drift,
as we test in section~\ref{sec:ob2response}.

The polarization convention matters in matching this result to the fast axial
limit. The slope~\eqref{eq:extraaxial} adds \(\omega\tau_5(\sigma_5-\kappa_5)/\chi_5\)
to~\eqref{eq:hydrochiralbaseline}. Assigning it to polarization therefore shifts
\(\lambda^{(1)}\) in~\eqref{eq:fastaxialmatching} by \(-\tau_5(\sigma_5-\kappa_5)/\chi_5\).
To see why, use~\eqref{eq:sourcedcontinuity} to write
\begin{equation}
-\partial_t\mathcal E_5
=-\partial_tE_5+\frac{1}{\chi_5}
\left(\mathcal C B\partial_z\mathcal E-\partial_z^2\mathcal J_5\right).
\label{eq:diagonalsplit}
\end{equation}
The first term accounts for the uniform polarization. The spatial derivatives
require the mixed shift and a change in \(\chi_{5,2}\). Together the shifts
in~\eqref{eq:splitshift} preserve the mixed response through first order in
momentum and the CMW dispersion through cubic order.

\section{Holographic tests of anomalous Maxwell--Cattaneo dynamics}
\label{sec:holography}
We identify the slow currents in two holographic models at large vector density.
We extract the coefficients of the theories in section~\ref{sec:eft}
and test their predictions for the CMW dispersion and the response to
oscillating fields.

\subsection{DBI--Chern--Simons models}
\label{sec:dbimodels}
In the vector--axial (VA) model, the vector and axial gauge fields have separate
Dirac--Born--Infeld (DBI) actions,
\begin{equation}
\begin{aligned}
S_{\rm VA}={}&-\int_M \dd^5x\left[
\sqrt{-\det(g+2\pi\alpha' F_V)}
+\sqrt{-\det(g+2\pi\alpha' F_A)}
\right]\\
&+\frac{\mathcal C}{6}\int_M A\wedge
(3F_V\wedge F_V+F_A\wedge F_A)+S_{\rm ct}.
\end{aligned}
\label{eq:dbiaction}
\end{equation}
Here \(F_V=\dd V\), \(F_A=\dd A\), and \(\alpha'\) sets the string scale. We suppress
a common probe normalization in densities, currents and correlators. The renormalized
on-shell bulk action generates the boundary current correlators. Its first variation
gives
\begin{equation}
\delta S_{\rm ren}=\int \dd^4x\,
\left(\langle J^\mu\rangle\delta a_\mu
+\langle J_5^\mu\rangle\delta a_{5\mu}\right).
\label{eq:bulkboundarydictionary}
\end{equation}
The sources \(a_\mu\) and \(a_{5\mu}\) are the boundary values of \(\delta V_\mu\) and
\(\delta A_\mu\), respectively.

Both models use Schwarzschild--AdS\(_5\) with unit AdS radius,
\begin{equation}
\dd s^2=r^2[-f(r)\dd t^2+\dd \boldsymbol x^2]
+\frac{\dd r^2}{r^2f(r)},\qquad
f(r)=1-\frac{r_h^4}{r^4}.
\label{eq:schadsmetric}
\end{equation}
The horizon radius \(r_h\) fixes the temperature through \(T=r_h/\pi\). The probe
limit decouples metric fluctuations from the charge sector.

The left--right (LR) model assigns a DBI determinant to each chirality, with opposite
Chern--Simons (CS) couplings for the left and right gauge fields,
\begin{equation}
\begin{aligned}
S_{\rm LR}={}&-\frac12\int_M \dd^5x\left[
\sqrt{-\det(g+2\pi\alpha' F_L)}
+\sqrt{-\det(g+2\pi\alpha' F_R)}
\right]\\
&+\frac{\mathcal C}{12}\int_M(L\wedge F_L\wedge F_L-R\wedge F_R\wedge F_R)
+\frac{\mathcal C}{3}\int_{\partial M}V\wedge A\wedge F_V+S_{\rm ct}.
\end{aligned}
\label{eq:lrdbi}
\end{equation}
The current convention~\eqref{eq:chiralcurrents} implies
\begin{equation}
L=V+A,\quad R=V-A\,;\qquad
F_L=F_V+F_A,\quad F_R=F_V-F_A.
\label{eq:chiralbulkrelations}
\end{equation}
Both chiralities have positive kinetic energy. The factor of one half matches
the VA vector equation of state at vanishing axial field. The Bardeen boundary
term cancels the total derivative in
\begin{equation}
L\wedge F_L\wedge F_L-R\wedge F_R\wedge F_R
=2A\wedge(3F_V\wedge F_V+F_A\wedge F_A)-4\dd (V\wedge A\wedge F_V).
\label{eq:chiralcsidentity}
\end{equation}
Both models thus reproduce the vector-conserving Ward identities
\eqref{eq:generalwardVA} with the same anomaly
coefficient~\cite{Gynther2010,Bardeen1969}. We use the bulk orientation \(\dd t\wedge
\dd x\wedge \dd y\wedge \dd z\wedge \dd r\), the induced boundary orientation and
\(F_{tz}=-E\).

The LR model follows the chiral assignment of flavor-brane
constructions~\cite{Yee2009,Rebhan2009,Karch2007,SakaiSugimoto2005}.
The VA model provides a bottom-up comparison. Around the vacuum the two
actions agree at Maxwell order. At finite density the mixed interactions generated
by~\eqref{eq:chiralbulkrelations} in the LR model affect axial fluctuations.

We absorb \(2\pi\alpha'\) into the gauge fields and rescale the currents and anomaly
coefficient consistently with~\eqref{eq:generalwardVA}. We fix the vector density
\(\bar\rho\) and set the axial density to zero. For a magnetic field along \(z\)
we take
\begin{equation}
V=\Phi(r)\dd t+\frac B2(x\,\dd y-y\,\dd x),
\qquad A=W(r)\dd z.
\label{eq:dbibackground}
\end{equation}
We impose horizon regularity with \(\Phi(r_h)=0\), so that
\(\Phi(\infty)=\bar\mu\)~\cite{Gynther2010}. The condition \(W(\infty)=0\)
sets the axial source to zero. The CS coupling induces an axial profile
\(W\) at first order in \(B\) and modifies the electric potential \(\Phi\)
at second order. The two models obey the same first integrals~\eqref{eq:backgroundprofiles}
with different DBI coefficients.

In thermal units the density and magnetic field are
\begin{equation}
\hat\rho=\frac{\bar\rho}{r_h^3}
=\frac{\bar\rho}{(\pi T)^3},\qquad
b=\frac{B}{r_h^2}
=\frac{B}{(\pi T)^2}.
\label{eq:thermalbackgroundparameters}
\end{equation}
While keeping the density dependence of the DBI action exact, we expand in a weak
magnetic field. At large density we require
\begin{equation}
1\ll\hat\rho\ll\epsilon^{-3/4},\qquad
|b|\ll1,\qquad |\mathcal C b|\ll1.
\label{eq:probecontrol}
\end{equation}
Here \(\epsilon=8\pi G_5\mathcal N\) compares the probe normalization \(\mathcal N\)
with the gravitational prefactor \(1/(16\pi G_5)\). The probe energy grows as
\(\hat\rho^{4/3}\), so the upper bound limits backreaction. At finite
\(\epsilon\) a momentum pole can still contribute at low frequencies. We take
\(\epsilon\to0\) at fixed \(\hat\rho,b\) before the low-frequency or large-density limit.

We perturb both gauge fields about~\eqref{eq:dbibackground} with momentum
parallel to the magnetic field. In radial gauge we write
\begin{equation}
(\delta V_M,\delta A_M)(t,z,r)
=(\delta V_M(r),\delta A_M(r))e^{-\ii \omega t+\ii kz},
\qquad \delta V_r=\delta A_r=0.
\label{eq:holographicfouriergauge}
\end{equation}
At nonzero field the longitudinal equations couple the vector and axial fields in the VA model
and separate into two chiral equations in the LR model. We give both systems
and their boundary conditions in appendix~\ref{app:profiles}.

Quasinormal modes (QNMs) and retarded correlators both require ingoing
waves at the horizon. The radial constraints and residual gauge freedom
leave two independent physical solutions. For each solution
\(j=1,2\) the gauge-invariant electric amplitudes are
\begin{equation}
e_j(r)=k\delta V_t^{(j)}(r)+\omega\delta V_z^{(j)}(r),
\qquad
e_{5,j}(r)=k\delta A_t^{(j)}(r)+\omega\delta A_z^{(j)}(r).
\label{eq:bulkelectric}
\end{equation}
The superscript \((0)\) denotes the leading boundary value. These values
form the source matrix \(\mathcal S\). A QNM is a nontrivial combination of the
ingoing solutions with vanishing physical sources~\cite{KovtunStarinets2005,Kaminski2010},
\begin{equation}
\underbrace{\begin{pmatrix}
e_1^{(0)}&e_2^{(0)}\\
e_{5,1}^{(0)}&e_{5,2}^{(0)}
\end{pmatrix}}_{\mathcal S(\omega,k)}
\begin{pmatrix}h_1\\h_2\end{pmatrix}=0,
\qquad
(h_1,h_2)\ne(0,0)
\quad\Longleftrightarrow\quad
\det\mathcal S(\omega,k)=0.
\label{eq:holoresponseprescription}
\end{equation}
At \(\omega=k=0\) the electric amplitudes vanish identically, so we
follow the conserved modes from nonzero momentum.

To compute retarded correlators we prescribe infinitesimal boundary sources
and read off the induced densities and currents~\cite{Kaminski2010,SonStarinets2002}.
For each ingoing solution \(j\) we evaluate the radial fluxes defined
in~\eqref{eq:radialmomenta} at the boundary. The resulting DBI contributions
to the densities and currents form column \(j\) of
\(\boldsymbol\Pi^t\) and \(\boldsymbol\Pi^z\), respectively.
Equation~\eqref{eq:boundarymomenta} fixes their signs.
For a linear combination with coefficients
\(\boldsymbol h=(h_1,h_2)^T\),
\begin{equation}
\boldsymbol e^{(0)}=\mathcal S\boldsymbol h,\qquad
\delta\boldsymbol J^0_{\rm DBI}=\boldsymbol\Pi^t\boldsymbol h,\qquad
\delta\boldsymbol J^z_{\rm DBI}=\boldsymbol\Pi^z\boldsymbol h .
\label{eq:ingoingcolumns}
\end{equation}
For temporal sources alone \(\boldsymbol e^{(0)}=k\boldsymbol a_t\).
For spatial sources alone the applied fields are \((E,E_5)^T=\ii\boldsymbol e^{(0)}\).
Eliminating \(\boldsymbol h\) and using~\eqref{eq:linearresponseconvention}
and~\eqref{eq:spatialconductivity} gives the density block \(G\) and conductivity,
including polarization~\eqref{eq:analyticpolarization},
\begin{equation}
G=-k\boldsymbol\Pi^t\mathcal S^{-1},\qquad
\boldsymbol\sigma(\omega,k)=-\ii\boldsymbol\Pi^z\mathcal S^{-1}.
\label{eq:holographicresponse}
\end{equation}
The local CS terms in~\eqref{eq:bzcontact} contribute only to the two
density--current blocks of~\eqref{eq:fullphysicalresponse}.

\subsection{Slow current modes at finite density}
\label{sec:bzeroqnm}
At \(B=0\), \(W\) vanishes and both models give the same electric profile at fixed density,
\begin{equation}
\partial_r\!\left(\frac{r^3\partial_r\Phi}{\sqrt{1-(\partial_r\Phi)^2}}\right)=0
\quad\Longrightarrow\quad
\Phi(r)=\int_{r_h}^{r}du\,
\frac{\bar\rho}{\sqrt{u^6+\bar\rho^2}}.
\label{eq:dbichargedbackground}
\end{equation}
The integration constant \(\bar\rho\) is the total vector density.
In the LR model each chirality carries half this density at the same
chemical potential. At zero momentum the vector perturbation in both
models obeys the same equation, obtained by setting \(B=k=0\)
in~\eqref{eq:va-field}--\eqref{eq:lr-flux},
\begin{equation}
\partial_r\left[
r^3f\sqrt{1+\bar\rho^2/r^6}\,\partial_r\delta V_z
\right]
+\frac{\omega^2}{rf}
\sqrt{1+\bar\rho^2/r^6}\,\delta V_z=0.
\label{eq:chargedfluctuationphysical}
\end{equation}
In the LR model both chiral determinants contain the background electric
field, so the axial perturbation obeys~\eqref{eq:chargedfluctuationphysical} as well.
In the VA model the axial determinant is independent of \(\Phi\), and the
axial equation follows by setting \(\bar\rho=0\).
The axial frequencies \(\omega/(\pi T)=\pm2m-2\ii m\),
\(m=1,2,\ldots\)~\cite{Myers2007}, then remain of order the temperature or higher.

At large density the vector equation~\eqref{eq:chargedfluctuationphysical}
admits a slowly damped mode on the imaginary frequency axis. Following the probe-brane
matching method~\cite{ChenLucas2017,AmorettiRongen2026}, we expand the ingoing
solution to first order in frequency. With the horizon normalization specified
in appendix~\ref{app:asymptotics}, integration of the radial flux
in~\eqref{eq:regularFlux} gives the boundary source in terms of \(\mathfrak r=r_h/r\),
\begin{equation}
\delta V_z^{(0)}
=1-\frac{\ii \omega}{\pi T}
\int_0^1\dd\mathfrak r\,
\frac{\sqrt{1+\hat\rho^2}\,\mathfrak r/
\sqrt{1+\hat\rho^2\mathfrak r^6}-1}
{1-\mathfrak r^4}
+O\!\left(\frac{\omega^2}{(\pi T)^2}\right).
\label{eq:dbigapasymptotic}
\end{equation}
The coefficient of \(-\ii\omega/(\pi T)\) in~\eqref{eq:dbigapasymptotic} grows as \(Q=\hat\rho^{1/3}\). To find the
zero of the boundary source we must therefore keep \(\omega Q/(\pi T)\)
fixed as the density increases, as in~\eqref{eq:slowrelaxationlimit}.
The uniform expansion~\eqref{eq:boundaryregionmatching} yields
\begin{equation}
\frac{\pi T}{\Gamma}=c_0 Q-1+O(Q^{-1}),\qquad
c_0=\frac{\Gamma_{\rm E}(1/6)\Gamma_{\rm E}(1/3)}{6\sqrt{\pi}},
\qquad \omega_g=-\ii\Gamma .
\label{eq:dbilargedensity}
\end{equation}
Here \(\Gamma_{\rm E}(x)\) is the Euler gamma function.
By~\eqref{eq:largedensityinputs}, \(\Gamma\sim(\pi T)^2/\bar\mu\).

\begin{figure}[!htbp]
\centering
\includegraphics[width=\textwidth]{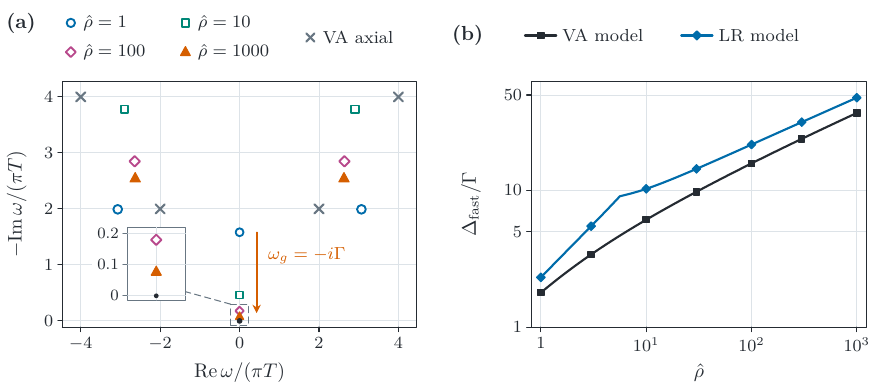}
\caption{Spectral separation at large charge density. (a) QNMs at \(B=k=0\).
The LR axial and vector poles coincide. (b) Nearest omitted \(|\omega|\) in units of \(\Gamma\).}
\label{fig:mcwindow}
\end{figure}

In figure~\ref{fig:mcwindow}(a) the lowest nonhydrodynamic vector pole approaches the conserved modes
at the origin as the density increases. To quantify the scale separation we define
\begin{equation}
\Delta_{\rm fast}=\min_{\text{omitted QNMs}}|\omega(k=0,B=0)|.
\label{eq:fastspectralscale}
\end{equation}
We exclude the conserved modes and the slow vector pole, together with its
degenerate axial partner in the LR model. The ratio
\(\Delta_{\rm fast}/\Gamma\) in figure~\ref{fig:mcwindow}(b) grows mainly
because \(\Gamma\) decreases. The next poles stay at frequencies of order
the temperature, whereas in the nonlinear gauge theory of~\cite{Ahn2025}
they move deeper into the complex frequency plane.

In the VA model the axial density still diffuses, but only the vector current
relaxes slowly. In the LR model both currents are slow even at zero axial density.
The models thus realize the two theories of section~\ref{sec:eft} separately.
Testing the reduction~\eqref{eq:fastaxialmatching} would require varying
the axial relaxation rate within a single model.

Differentiating~\eqref{eq:dbichargedbackground} and imposing regularity in a
uniform electric field~\cite{Karch2007,Mas2009} give
\begin{equation}
\chi^{-1}=\int_{r_h}^{\infty}\dd r\,
\frac{r^6}{(r^6+\bar\rho^2)^{3/2}},
\qquad
\frac{\sigma}{\pi T}=\sqrt{1+\hat\rho^2}.
\label{eq:zerobstaticinputs}
\end{equation}
These quantities fix the diffusion constant through~\eqref{eq:einsteinrelations}. The position and residue of the uniform
conductivity pole give \(\Gamma,\Xi\) and hence \(\kappa=\sigma-\Xi/\Gamma\).
By~\eqref{eq:app-kappa} the regular fraction \(\kappa/\sigma\) falls as \(Q^{-2}\).
At \(\hat\rho=100\) the pole carries \(98.7\%\) of the DC conductivity.

With these static and zero-momentum inputs we solve~\eqref{eq:vectorcurrentkernel}
at \(\hat\rho=100\) and compare both branches with the diffusive and gapped
QNMs at thirteen nonzero momenta up to \(k/(\pi T)=0.06\). Including \(\kappa\) improves agreement for both branches even with a
constant relaxation rate. Setting \(\kappa=0\) at fixed DC conductivity
leaves \(D\) unchanged but shifts the \(k^2\) term of the gapped branch
in~\eqref{eq:singlememorygap}. At zero momentum the pole and constant
term in~\eqref{eq:currentweightdefinition} reproduce the complex
conductivity to about one percent up to \(\omega=2\Gamma\).
The leading correction is the electric polarization~\eqref{eq:app-optical}.

\subsection{Transport coefficients and collective modes in a weak magnetic field}
\label{sec:smallbkqnm}
We now turn on a weak magnetic field. Inserting the electric profile
\eqref{eq:dbichargedbackground} into the axial equation in~\eqref{eq:backgroundprofiles}
gives, in the radial coordinate of~\eqref{eq:schadsmetric},
\begin{equation}
\begin{aligned}
-r^3f\,\partial_rW
&=\mathcal C B\Phi+O(B^3)
&&\text{(VA model)},\\
-r^3f\sqrt{1+\bar\rho^2/r^6}\,\partial_rW
&=\mathcal C B\Phi+O(B^3)
&&\text{(LR model)}.
\end{aligned}
\label{eq:csefirstintegrals}
\end{equation}
The same boundary current \(J_5^z=\mathcal C\bar\mu B\) thus arises from
different axial profiles. In the LR model the density suppresses the radial
gradient of \(W\).

\begin{figure}[!htbp]
\centering
\includegraphics[width=\textwidth]{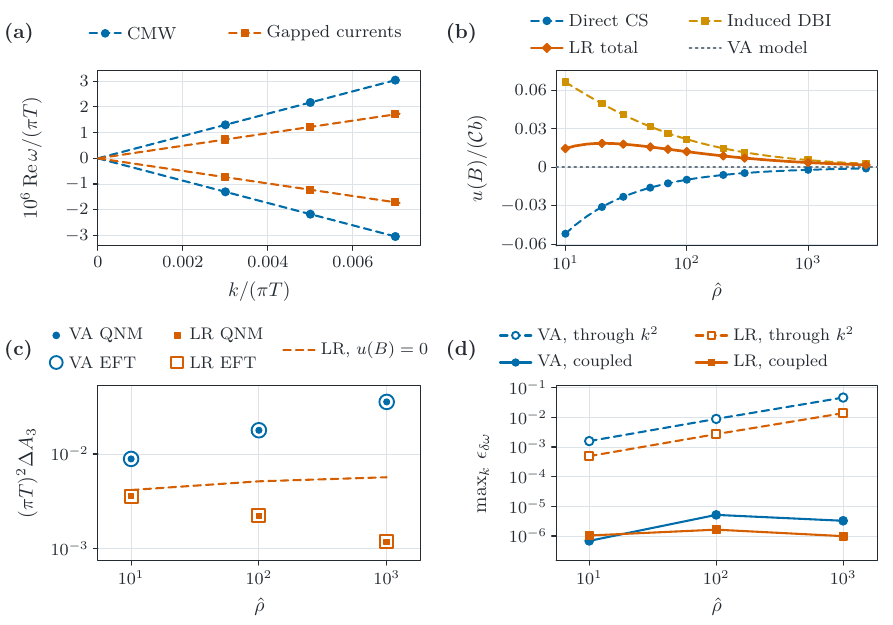}
\caption{Charge and current modes. (a) LR dispersions at \(\hat\rho=100\).
(b) Weak-field drift. (c)~Cubic CMW correction. (d) Errors in gapped mode shifts at momenta omitted from the fit.}
\label{fig:anomaloussplitting}
\end{figure}

We solve~\eqref{eq:va-field}--\eqref{eq:lr-flux} on these backgrounds to test
whether the hierarchy in figure~\ref{fig:mcwindow} persists at nonzero field
and momentum. Unless otherwise stated we use
\(b=0.02\), \(\mathcal C=1\) and \(\hat\rho=10,100,1000\). We extend~\eqref{eq:fastspectralscale} to the
largest momenta in figure~\ref{fig:anomaloussplitting}(d), \(k/(\pi T)=0.027\) (VA)
and \(0.015\) (LR), comparing the nearest omitted \(|\omega|\) with
the largest \(|\omega_g|\) at the same field and momentum. As the density
increases, their ratio grows from about 6 to 39 in the VA model and from
10 to 48 in the LR model. At the two higher densities an independent search without
initial frequency estimates finds no additional slow modes.

\begin{table}[!htbp]
\centering
\begin{tabularx}{\linewidth}{@{}>{\raggedright\arraybackslash}p{.235\linewidth}Y>{\raggedright\arraybackslash}p{.27\linewidth}@{}}
\toprule
Bulk observable & Extraction & Effective coefficients\\
\midrule
Static density response & Static limit~\eqref{eq:kuboextraction} and \(k^2\) slopes
after subtracting polarization~\eqref{eq:staticsubtraction} &
\(\chi,\chi_5,\chi_2,\chi_{5,2}\)\\
Conductivity at \(k=0\) & Current pole and residue~\eqref{eq:conductivitypoleweights}
and regular part~\eqref{eq:homogeneousfit} &
\(\Gamma,\Xi,\kappa,c\) \newline \(\sigma_5,c_5\) (VA axial)\\
Gapped QNMs & Drift in the LR model and damping in both
models~\eqref{eq:lrgapdispersion}--\eqref{eq:extractrate} &
\(\alpha,\alpha_5\) (LR), \(\gamma''(0)/2\)\\
Mixed VA response & Density residue~\eqref{eq:va-bulkresidue} and regular
part~\eqref{eq:regularmixedlimit} & \(\eta,\lambda\)\\
Mixed LR response & Simple pole and regular part
of \(\mathcal M\)~\eqref{eq:app-projection}--\eqref{eq:LRregularlimit} & \(\eta_{\rm pair},\lambda\)\\
\bottomrule
\end{tabularx}
\caption{Holographic inputs for anomalous Maxwell--Cattaneo dynamics.}
\label{tab:matching}
\end{table}

Table~\ref{tab:matching} lists the inputs for the current equations
\eqref{eq:extendedcurrentlaw} and~\eqref{eq:singlevectorevolution}--\eqref{eq:singleaxiallaw}.
We first obtain \(\chi,\chi_5\) from the static density response.
At \(k=0\) the vector conductivity gives the relaxation rate \(\Gamma\)
and pole weight \(\Xi\). Subtracting the anomaly pole and the current pole
in~\eqref{eq:subtractedopticalresponse} leaves
\begin{equation}
\sigma(\omega,0)
-\frac{\ii (\mathcal C B)^2}{\chi_5(\omega+\ii 0^+)}
-\frac{\Xi}{\Gamma-\ii \omega}
=\kappa-\ii \omega c+O(\omega^2).
\label{eq:homogeneousfit}
\end{equation}
The intercept and slope fix \(\kappa\) and \(c\). Equation~\eqref{eq:currentweightdefinition}
then gives \(\tau=1/\Gamma\) and \(\sigma=\kappa+\Xi/\Gamma\).
In the VA model we fit the anomaly pole and regular terms through \(\omega^2\)
simultaneously, checking the residue against~\eqref{eq:subtractedopticalresponse}.
The axial channel has only the anomaly pole at low frequency, so its regular
part gives \(\sigma_5,c_5\). In the LR model we use contour integrals and
both channels give the same coefficients. We then remove polarization
from the static slopes by~\eqref{eq:staticsubtraction}.

The gapped QNMs determine the drift and the spatial correction to the
relaxation rate. We fit the LR pair at eight equally spaced momenta in
\(0.00125\leq k/(\pi T)\leq0.00475\) to
\begin{equation}
\omega_{g,\pm}=-\ii \Gamma(B)\pm u(B)k
+\ii c_g^{(2)}(B)k^2+O(k^3).
\label{eq:lrgapdispersion}
\end{equation}
We extrapolate \(\operatorname{Re}\omega_{g,+}/k\) and
\([\operatorname{Im}\omega_{g,+}(k)-\operatorname{Im}\omega_g(0)]/k^2\)
quadratically in \(k^2\). The intercepts give \(u(B)\) and \(c_g^{(2)}\),
with \(\alpha=\alpha_5=u(B)/B\) by~\eqref{eq:chiralsigmapoles}.
For the VA pole only the second fit is needed, at four momenta in
\(0.001\leq k/(\pi T)\leq0.004\). In both models we compute \(\omega_g(0)\)
and \(\omega_g(k)\) with the same solver and radial resolution.

In both models charge redistribution contributes to \(c_g^{(2)}\).
Subtracting it using~\eqref{eq:dampingfeedback} and~\eqref{eq:chiralbranches}
isolates the spatial correction to the relaxation rate,
\begin{equation}
\frac12\gamma''(0)
=\frac{\sigma-\kappa}{\chi}-c_g^{(2)}(B).
\label{eq:extractrate}
\end{equation}
The two terms nearly cancel at large density. Computing the frequency
difference on the same grid avoids amplifying a small offset in the gap
by \(1/k^2\). In the LR model we check the result by differentiating the
source condition~\eqref{eq:holoresponseprescription} twice at \(k=0\). We use
\eqref{eq:spatialrateexpansion} for the LR model and its stable extension
\eqref{eq:positivegradientcompletion} for the VA model.

To extract \(\boldsymbol\sigma_{\rm tr}\) in~\eqref{eq:solvedcurrents},
we remove polarization and undo charge redistribution using~\eqref{eq:lrtransientresponsematch}
or~\eqref{eq:vaextractioninverse}. In the LR model charge redistribution changes
the residues at first order in momentum and the frequencies only at second order.

In the VA model the CSE and the gradient in~\eqref{eq:singleaxiallaw}
both induce axial density. Near the vector pole, \eqref{eq:sourcedcontinuity} gives
\begin{equation}
n\simeq\frac{\ii k\mathcal J}{\Gamma},\qquad
n_5\simeq-\frac{\mathcal C Bk^2\mathcal J}{\Gamma^2\chi}
(1-\eta\Gamma\chi).
\label{eq:memorymodeoverlaps}
\end{equation}
The ratio \(n_5/n\) fixes the mixed residue relative to the vector residue.
To determine \(\eta\) we match the bulk mixed residue~\eqref{eq:va-bulkresidue}
at \(k/(\pi T)=0.006\) to the prediction of~\eqref{eq:fullretardedmatrix}
using~\eqref{eq:singlematchedkernel} with \(\lambda=0\).
The regular term follows by subtracting the pole in~\eqref{eq:singlecorekernel},
\begin{equation}
\lambda=
\lim_{\omega\to0}\lim_{k\to0}
\left[
\frac{(\boldsymbol\sigma_{\rm tr})_{12}}
{-\ii k\mathcal C B}
-\frac{\eta\Xi}{\gamma(k)-\ii \omega}
\right].
\label{eq:regularmixedlimit}
\end{equation}
Taking the momentum limit first avoids the density poles.
Repeating the extraction with this \(\lambda\) changes \(\eta\) by
less than one part in \(10^5\). Equation~\eqref{eq:singlememoryreciprocity}
then gives \(\zeta_5=\eta\kappa-\lambda\) and \(\zeta=\zeta_5-\eta\sigma\).

In the LR model the difference between the two chiral transport
conductivities in~\eqref{eq:lrtransientresponsematch} is twice the mixed
conductivity. Its first derivative at \(k=0\) determines \(\mathcal M(\omega)\)
in~\eqref{eq:LR-laurent}. Multiplying by \((\Gamma-\ii\omega)^2\) removes
the pole. The value and slope of the resulting function at \(\omega_g=-\ii\Gamma\)
isolate the drift and the residue gradient,
\begin{equation}
\frac{\Xi u(B)}{\mathcal C B}
=\lim_{\omega\to\omega_g}(\Gamma-\ii\omega)^2\mathcal M(\omega),\qquad
2\Xi\eta_{\rm pair}=\ii\lim_{\omega\to\omega_g}\partial_\omega
\big[(\Gamma-\ii\omega)^2\mathcal M(\omega)\big].
\label{eq:app-projection}
\end{equation}
The double pole gives an independent check of the QNM slope \(u(B)\).
Subtracting the two pole terms determined by~\eqref{eq:app-projection} leaves the regular part,
whose zero-frequency limit is
\begin{equation}
\lambda=\lim_{\omega\to0}\left[
\mathcal M(\omega)-\frac{\Xi u(B)}{\mathcal C B(\Gamma-\ii\omega)^2}
-\frac{2\Xi\eta_{\rm pair}}{\Gamma-\ii\omega}\right].
\label{eq:LRregularlimit}
\end{equation}
Reciprocity gives \(\lambda_5=\lambda\) by~\eqref{eq:generalreciprocity}.
The force gradients \(\zeta=\zeta_5\) then follow from~\eqref{eq:lrgradientdefinition}.

We use the QNM slope for \(u(B)\) in all predictions. Neither the CMW
dispersion nor the real-frequency data in figure~\ref{fig:matrixresponse}
enter table~\ref{tab:matching}.

For the finite-momentum tests we use~\eqref{eq:singlematchedkernel} or~\eqref{eq:chiralfinite}
with the uniform susceptibilities. Only the cubic CMW coefficient also
requires the static gradients~\eqref{eq:intrinsicgrad}.

Figure~\ref{fig:anomaloussplitting}(a) shows two distinct velocities.
The susceptibilities and anomaly fix the CMW speed \(v\). The slope \(u(B)\)
of the gapped branches measures the drift of the relaxing currents. At \(\hat\rho=100\) their ratio \(u(B)/v\)
is about \(0.56\). The CMW attenuation follows from the diffusion constants
in~\eqref{eq:generalcmwexpansion}. In the VA model \(\chi_5=2(\pi T)^2\)
and \(D_5=1/(2\pi T)\) to leading order in the field. Using
\eqref{eq:zerobstaticinputs} in~\eqref{eq:eftuniformcmw}, we find at large density
\begin{equation}
v\sim\sqrt{\frac{c_0}{6}}\,\mathcal C b\,\hat\rho^{-1/3},
\qquad
\frac{k_c}{\pi T}\sim\sqrt{\frac{6}{c_0}}\,|\mathcal C b|\,\hat\rho^{-2/3}.
\label{eq:dbilargedensitycmw}
\end{equation}
The VA expansion requires \(|k|\ll k_c=2|v|/|D-D_5|\). In the LR model
\(v\propto\hat\rho^{-2/3}\) and equal diffusivities remove this restriction.

Figure~\ref{fig:anomaloussplitting}(b) separates two contributions to the LR drift. The CS interaction
mixes the currents directly and induces \(W\). The resulting DBI term
proportional to \((\partial_r\Phi)(\partial_rW)\) changes sign between
chiralities in~\eqref{eq:lr-field}. Switching off the explicit CS coupling
in~\eqref{eq:lr-flux} at fixed background isolates this term. The direct
CS contribution partly cancels it. Both require the anomaly since \(W=0\)
at \(\mathcal C=0\) by~\eqref{eq:csefirstintegrals}.
Evaluating~\eqref{eq:app-drift} at lower densities gives a drift
reversal near \(\hat\rho=5.5\). At large density,
\begin{equation}
\lim_{b\to0}\frac{u(B)}{v}=1-\frac{3}{c_0 Q}+O(Q^{-2}),
\qquad \lim_{b\to0}\frac{v}{\mathcal C b}\sim\frac{c_0}{3Q^2}.
\label{eq:drift-ratio}
\end{equation}
The two velocities become equal to leading order even as both vanish. Extrapolating
the gapped QNMs first in momentum and then in field confirms the leading correction.

Figure~\ref{fig:anomaloussplitting}(c) tests the first CMW dispersion coefficient sensitive to current
relaxation. We subtract \(A_3^{\rm hyd}\) in~\eqref{eq:cubicdefinition}
from the cubic coefficient obtained by expanding the bulk source condition
\eqref{eq:holoresponseprescription}. For the VA model the hydrodynamic term
is large. We therefore evaluate the static susceptibilities and DC
conductivities on the same radial grid as the CMW
using~\eqref{eq:staticwronskian} and the horizon flux described below it.
The open symbols show the effective theory (EFT) prediction obtained by adding
the dynamical contribution~\eqref{eq:cubiccmw} and the static correction~\eqref{eq:cubicstatic}. The predictions agree with the QNMs for both models. The dashed curve sets \(u(B)=0\) in the LR model
at fixed \(\eta_{\rm pair}\) and \(\lambda\), with the force gradients
adjusted according to~\eqref{eq:lrgradientdefinition}. The factor \(v-u(B)\)
in~\eqref{eq:LR-cubic} explains why drift reduces the correction by more
than half at \(\hat\rho=100\).

Figure~\ref{fig:anomaloussplitting}(d) tests the momentum dependence of the gapped modes beyond the
terms fitted in~\eqref{eq:lrgapdispersion}. In~\eqref{eq:extendedmodecondition}
we form \(P_J\) from the same pole denominators as in~\eqref{eq:singlematchedkernel}
or~\eqref{eq:chiralfinite}, including \(\gamma(k)\).
We test three momenta not used in the fit, \(k/(\pi T)=0.009,0.017,0.027\) in the VA model
and \(0.004,0.009,0.015\) in the LR model. To remove the common gap, we
compare the complex shifts \(\delta\omega=\omega_g(k)-\omega_g(0)\).
The largest relative error \(\epsilon_{\delta\omega}\) over these momenta
can reach a few percent for the quadratic dispersion. Solving the coupled
density and current equations with the same coefficients reduces it below
\(10^{-5}\) at all three densities.

\subsection{Magnetic drift and the chiral response}
\label{sec:ob2response}
The frequency shifts in figure~\ref{fig:anomaloussplitting}(d) are
insensitive to \(\eta\) and \(\eta_{\rm pair}\) at leading order.
A more direct test of these couplings is to predict the pole residues
and the response to oscillating fields using table~\ref{tab:matching}.

For the VA model, each axial density insertion in~\eqref{eq:memorymodeoverlaps}
brings an extra factor of \(Bk\). The density residue matrix at the isolated
pole has rank one. By reciprocity and~\eqref{eq:fullretardedmatrix} its axial entry is
\(R_{n_5n_5}=R_{nn_5}^2/R_{nn}\), where \(R_{AB}\) is the residue of
\(G^R_{AB}\). Since \(\eta<0\), the factor
\((1-\eta\Gamma\chi)^2\) enhances the axial residue.
At \(k/(\pi T)=0.003,0.009,0.017,0.027\) the coupled equations reproduce
the complex residues to within \(10^{-4}\). The damping fit uses the pole position at the first momentum, and
the extraction of \(\lambda\) uses complex-frequency data at all four.
Neither fit uses these residues.
Setting \(\eta=0\) at fixed \(\lambda\) underestimates the axial residue
by nearly a third at \(\hat\rho=100\).

\begin{figure}[!htbp]
\centering
\includegraphics[width=\textwidth]{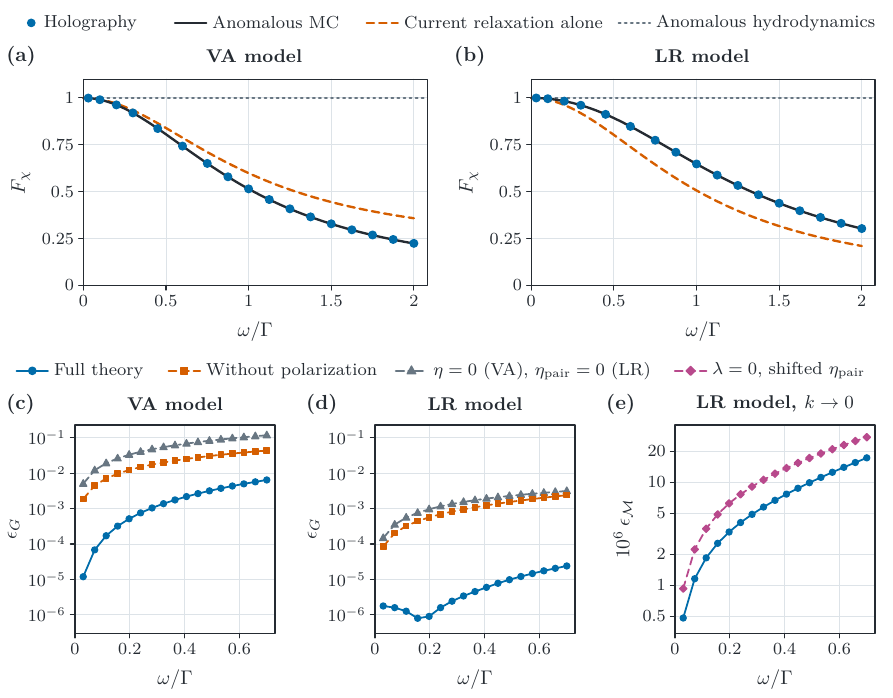}
\caption{Chiral response at \(\hat\rho=100\). (a,b) Spectral response \(F_\chi\).
(c,d) Matrix errors at \(k/(\pi T)=0.009\).
(e) Absorbing \(\lambda\) into \(\eta_{\rm pair}\) increases the error in \(\mathcal M\).}
\label{fig:matrixresponse}
\end{figure}

Figure~\ref{fig:matrixresponse}(a,b) compares the normalized spectral response
\eqref{eq:normalizedchiralresponse} with the bulk result at seventeen real
frequencies from \(0.03\Gamma\) to \(2\Gamma\) in each model. All curves
include the CME and CSE. The curves for current relaxation alone omit
magnetic mixing between the transport currents. In the VA model the
imaginary part of~\eqref{eq:realmixedresponse} gives
\begin{equation}
(D+D_5)F_\chi
=D_5+\frac{\kappa}{\chi}
+\frac{D-\kappa/\chi}{1+\omega^2\tau^2}
+\eta\Xi\frac{\omega^2\tau^2}{1+\omega^2\tau^2}.
\label{eq:singlememorychiralresponse}
\end{equation}
The current lags behind the driving force as the frequency increases.
The negative \(\eta\) in~\eqref{eq:singlememorychiralresponse} suppresses
the spectrum while enhancing the axial density residue.

In the LR model the gapped poles shift in opposite directions. Their mixed
residues also have opposite signs, so the two shifts reinforce each other.
Writing \(y=\omega/\Gamma\) and inserting~\eqref{eq:LR-laurent}
into~\eqref{eq:hydrochiralbaseline} gives
\begin{equation}
F_\chi=\frac{\kappa}{\sigma}+\frac{1-\kappa/\sigma}{1+y^2}
+\frac{u(B)}{v}\left(1-\frac{\kappa}{\sigma}\right)\frac{y^2}{(1+y^2)^2}
+\frac{\eta_{\rm pair}\Xi}{D}\frac{y^2}{1+y^2}.
\label{eq:twomemorychiralresponse}
\end{equation}
The first two terms give the response to current relaxation alone,
\(F_\chi^{\rm rel}\). The third, \(\Delta F_\chi^{\rm drift}\), reaches its
largest magnitude at \(\omega=\Gamma\), where
\begin{equation}
\left.\frac{\Delta F_\chi^{\rm drift}}{F_\chi^{\rm rel}}\right|_{\omega=\Gamma}
=\frac{u(B)}{2v}\frac{\sigma-\kappa}{\sigma+\kappa}
\quad\xrightarrow{\ b\to0,\ \mathrm{then}\ Q\to\infty\ }\quad\frac12 .
\label{eq:driftenhancement}
\end{equation}
The splitting in figure~\ref{fig:anomaloussplitting}(a) is below \(10^{-4}\)
of the damping rate. Yet the common factor \(Bk\) cancels in the ratio of
the current and density contributions to the mixed spectrum. The velocity
ratio \(u(B)/v\) in~\eqref{eq:driftenhancement} thus accounts for most of the
enhancement in figure~\ref{fig:matrixresponse}(b). At \(\omega=\Gamma\)
drift alone raises the response by about \(27\%\) over \(F_\chi^{\rm rel}\).

\smallskip\noindent\emph{Finite-frequency tests.}
The real term \(-\omega\lambda\) in~\eqref{eq:hydrochiralbaseline} drops out of
\(F_\chi\). To test the full complex response we compare~\eqref{eq:fullphysicalresponse},
including polarization~\eqref{eq:analyticpolarization}, with the bulk correlators at fixed
momentum in figure~\ref{fig:matrixresponse}(c,d). At each frequency from
\(0.03\Gamma\) to \(0.7\Gamma\), \(\epsilon_G\) is the largest relative error
among the 16 entries of \(\boldsymbol G^R\). At fixed \(\lambda\) the error increases in both
models if we omit polarization or set the residue gradient to zero, adjusting
the force couplings by~\eqref{eq:singlememoryreciprocity} or~\eqref{eq:lrgradientdefinition}.
In the VA model, setting \(\lambda=0\) at fixed
\(\eta\) increases the maximum relative error in \(G^R_{J^zJ_5^z}\) by more
than an order of magnitude.

Figure~\ref{fig:matrixresponse}(e) tests whether the regular LR term \(\lambda\)
can be absorbed into the pole residue. Both \(\mathcal M(0)\) and
the cubic CMW coefficient~\eqref{eq:LR-cubic} depend on
\(\eta_{\rm pair}\) and \(\lambda\) only through
\(2\Xi\eta_{\rm pair}/\Gamma+\lambda\). Dropping the time derivative of the mixed force gradient
in~\eqref{eq:extendedcurrentlaw} at fixed \(\zeta\) preserves this
combination by~\eqref{eq:lrgradientdefinition}. The slow pole now carries the previously instantaneous contribution.
At fixed drift and diagonal conductivities, \eqref{eq:LR-laurent} gives the change
\begin{equation}
\lambda\mapsto0,\qquad
\eta_{\rm pair}\mapsto\eta_{\rm pair}+\frac{\Gamma\lambda}{2\Xi}
\quad\Longrightarrow\quad
\delta\mathcal M(\omega)=\frac{\Gamma\lambda}{\Gamma-\ii\omega}-\lambda
=\frac{\ii\omega\lambda}{\Gamma-\ii\omega}.
\label{eq:distinguishregular}
\end{equation}
The two prescriptions agree at zero frequency but predict different phases
at finite frequency. We test them on the real axis using~\eqref{eq:lrtransientresponsematch},
independently of the complex frequencies used for matching.
We measure the relative error \(\epsilon_{\mathcal M}\) by dividing the
absolute difference between the predicted and bulk values by \(|\mathcal M_{\rm bulk}|\).
Keeping \(\lambda\) improves agreement at all seventeen frequencies shown in
figure~\ref{fig:matrixresponse}(e) for \(\hat\rho=100\). We find the same trend at
\(\hat\rho=10\) and \(1000\). The diagonal conductivities in~\eqref{eq:hydrochiralbaseline}
can partially mask this difference in the physical correlator (see appendix~\ref{app:tests}).

\smallskip\noindent\emph{Large-density limit.}
To explain figure~\ref{fig:matrixresponse}(b) we evaluate the drift integral~\eqref{eq:app-drift}
with a unit boundary source. We take \(k\to0\) at fixed positive frequency
and isolate the term linear in \(B\). We then increase the density at fixed
\(y=\omega/\Gamma\), with the zero-field rate \(\Gamma\).
Equation~\eqref{eq:app-spectrum} gives the full dependence on \(y\),
\begin{equation}
F_\chi(y\Gamma)=\frac{1}{1+y^2}
+\left(1-\frac{3}{c_0 Q}\right)\frac{y^2}{(1+y^2)^2}+O(Q^{-2}),
\quad Q=\hat\rho^{1/3}.
\label{eq:lr-full-scaling}
\end{equation}
Equations~\eqref{eq:drift-ratio} and~\eqref{eq:app-kappa} identify the second
term as magnetic drift through order \(Q^{-1}\). Residue gradients and
regular terms contribute only at \(O(Q^{-2})\) in the sum. In the limit
\(u(B)/v\to1\) the two contributions combine to give
\begin{equation}
\lim_{Q\to\infty}F_\chi(y\Gamma)=1-\frac{y^4}{(1+y^2)^2}.
\label{eq:lr-quartic}
\end{equation}
At \(y=1\), \eqref{eq:lr-quartic} gives \(3/4\), a \(50\%\) enhancement over
\(1/2\) from relaxation alone. Ordinary anomalous hydrodynamics gives unity.
The limit also holds for arbitrarily small fixed \(y\) (see below~\eqref{eq:app-spectrum}).
For \(y\ll1\) the \(+y^2\) from drift exactly cancels the \(-y^2\) from
current relaxation, leaving \(1-F_\chi=y^4+O(y^6)\).

\begin{figure}[!htbp]
\centering
\includegraphics[width=\textwidth]{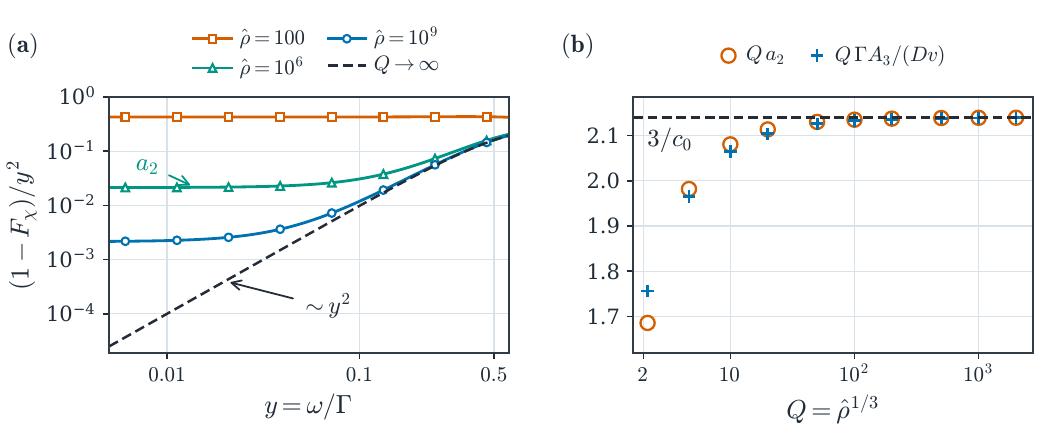}
\caption{Low-frequency cancellation in the LR model. (a) Crossover from
quadratic to quartic suppression. (b) Common scaling of the spectral
and CMW coefficients.}
\label{fig:lr-cancellation}
\end{figure}

At large but finite density the initial decrease remains quadratic,
\(F_\chi=1-a_2y^2+O(y^4)\). The low-frequency plateau in
figure~\ref{fig:lr-cancellation}(a) gives \(a_2\). The dashed curve follows from~\eqref{eq:lr-quartic}.
The quadratic regime shrinks with increasing density, and the quartic term dominates for
\(\sqrt{3/(c_0Q)}\ll y\ll1\).

Figure~\ref{fig:lr-cancellation}(b) compares two independent calculations. The response to a unit
source gives \(a_2\), while the source-free CMW dispersion gives
\(\Gamma A_3/(Dv)\). Both approach the same leading term
\(3/(c_0Q)\) derived in~\eqref{eq:app-cubic-asym}.

\begin{figure}[!htbp]
\centering
\includegraphics[width=\textwidth]{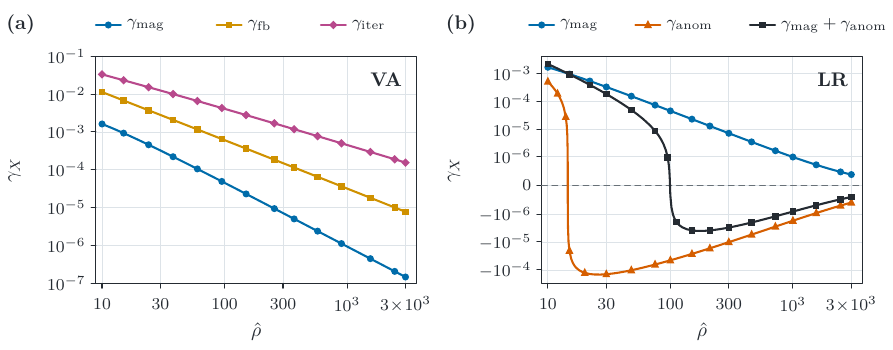}
\caption{Contributions to the magnetic shift~\eqref{eq:ob2gapdecomposition} at \(\mathcal C=1\).
(a) VA model. (b) LR model with a symmetric logarithmic scale on the vertical axis.}
\label{fig:ob2summary}
\end{figure}

\smallskip\noindent\emph{Magnetic corrections to current relaxation.}
At zero momentum the field changes the lifetime even though the splitting
vanishes. At fixed temperature and density the leading shift allowed by
section~\ref{sec:consistency} is quadratic,
\begin{equation}
\frac{\Gamma(B)-\Gamma(0)}{\pi T}
=b^2\left[\gamma_{\rm mag}
+\mathcal C^2\gamma_{\rm anom}\right]+O(b^4).
\label{eq:ob2gapdecomposition}
\end{equation}
In figure~\ref{fig:ob2summary} the direct contribution \(\gamma_{\rm mag}\)
survives at \(\mathcal C=0\). Only in the VA model do we decompose
\(\gamma_{\rm anom}=\gamma_{\rm fb}+\gamma_{\rm iter}\) into the shift of
\(\Phi\) and two CS insertions in the fluctuation equations. In the LR model
\(W\) also modifies the kinetic terms of both currents.

All three contributions increase damping in figure~\ref{fig:ob2summary}(a).
Varying the pole equation at fixed density before taking the large-density
limit gives, by~\eqref{eq:densitymatchingvariation},
\begin{equation}
\gamma_{\rm mag}\sim\frac{\hat\rho^{-5/3}}{6c_0^2},
\qquad
\gamma_{\rm fb}\sim\frac{\pi+2\log 2}{8c_0}\,\hat\rho^{-4/3},
\qquad
\gamma_{\rm iter}\sim\frac{1}{2\hat\rho}.
\label{eq:magneticdensitypowers}
\end{equation}
The iterated term dominates because at \(B=0\) the VA axial fluctuation
retains its Maxwell form. In~\eqref{eq:mag-potentials} its contribution
is weighted by \(\mathfrak r\) throughout the bulk. In the LR model the
electric background suppresses this weight by
\((1+\hat\rho^2\mathfrak r^6)^{-3/2}\).
The two shifts now have the same power of density,
\begin{equation}
\gamma_{\rm mag}^{\rm LR}\sim\frac{\hat\rho^{-5/3}}{6c_0^2},
\qquad
\gamma_{\rm anom}^{\rm LR}\sim-\frac{c_0}{6}\,\hat\rho^{-5/3}.
\label{eq:lrmagneticdensitypowers}
\end{equation}
The negative sign comes from the induced profile and mixed DBI terms.
In~\eqref{eq:lrasymptoticanomalyamplitude} the radial integrals contribute
\(-2c_0/3\), outweighing the endpoint term \(c_0/2\). At \(\mathcal C=1\)
the anomaly contribution changes sign first. Only at higher density does it
overcome the direct increase in damping and lengthen the current lifetime.

\section{Discussion and outlook}
\label{sec:discussion}
Our linear theory distinguishes two effects of a magnetic field on chiral
transport. The CME and CSE couple the densities and give rise to the
gapless CMW. When both currents relax slowly, a gradient of either can
also drive the other.

The two holographic models share the same anomaly coefficient and, at zero magnetic
field, the same vector equation of state and vector fluctuation equations. Yet a
large vector density produces a single slow current in the VA model and a degenerate
pair in the LR model. Only in the LR model do the axial fluctuations couple to the
radial electric field at zero magnetic field. Identifying the slow currents therefore
requires information beyond equilibrium thermodynamics and anomaly matching.

The gapped frequencies shift quadratically in momentum at unequal relaxation
rates. At degeneracy they acquire opposite slopes. This magnetic drift describes
the propagation of current perturbations as they decay. Independently tunable
rates would allow a microscopic test of the crossover in~\eqref{eq:gappedsecondorderblock}.

The direction of drift relative to the CMW depends on how the currents relax. The fully delayed variant of
AVFD~\cite{Shi2018AVFD} relaxes the entire spatial current, including the CME and CSE.
For exchange-symmetric channels without sources, this fixes \(u(B)=-v\)
by~\eqref{eq:delayedcmelimit}. Within each chirality the two modes then travel in
opposite directions. In the LR model at \(\hat\rho=100\) they travel in the same
direction at different speeds.

Magnetic drift affects charge propagation and chiral transport in complementary
ways. In the LR model the relaxing current responds to a density wave at the
shifted frequency \(\omega-u(B)k\). When the current and the CMW propagate
in the same direction, drift reduces the cubic correction to the dispersion
in~\eqref{eq:LR-cubic} and enhances the mixed spectrum in~\eqref{eq:twomemorychiralresponse}.
Figures~\ref{fig:anomaloussplitting}(c) and~\ref{fig:matrixresponse}(b)
illustrate these effects. Both contributions change sign if the drift reverses relative
to the wave. Reversing the magnetic field alone reverses both velocities
and leaves their ratio unchanged.

In the weak-field, large-density limit, drift cancels the quadratic decrease
of the LR spectrum due to current relaxation, leaving the quartic dependence
in figure~\ref{fig:lr-cancellation}. In the VA model there is no drift. The same gradient coupling
that enhances the axial density residue in~\eqref{eq:memorymodeoverlaps} suppresses
the spectrum in figure~\ref{fig:matrixresponse}(a). Neither effect can be inferred
from the pole positions alone.

Two open questions guide our ongoing work. The first is whether a stronger
magnetic field can make the splitting comparable to the damping while the
pair remains isolated from higher modes. At large density the anomaly increases
the damping in the VA model but decreases it in the LR model. In the latter
the induced axial profile and mixed DBI interactions outweigh the positive
endpoint term in~\eqref{eq:lrasymptoticanomalyamplitude}. At \(\mathcal C=1\)
the net effect is a longer current lifetime (figure~\ref{fig:ob2summary}(b)).
We are extending the LR calculation to finite fields at fixed temperature
and density. The transverse spectrum will help determine whether a helical
instability intervenes first~\cite{Chuang2010,BuLin2018}.

The second question is how thermal fluctuations of the relaxing currents
modify the chiral response near the relaxation rate. We are exploring a
nonlinear Schwinger--Keldysh description of the densities and
currents~\cite{Crossley2015,Glorioso2017,Jain2024,Mullins2023}.
At quadratic order it should reproduce the retarded response of
section~\ref{sec:response}, with dynamical KMS symmetry constraining current
noise~\cite{Ahn2025,LiuSunWu2024,Amoretti2026}. The density dependence of the
relaxation rates and magnetic couplings generates interactions between
current fluctuations and the CMW. Extending the fluctuation analysis of diffusion
with a gapped mode~\cite{Abbasi2026,Abbasi2024Gapped} to the mixed correlator would
give the leading correction to \(F_\chi\). Its frequency dependence would reveal
whether shifts of the transport coefficients suffice to describe the corrected
spectrum.

Dirac and Weyl semimetals offer a possible experimental setting.
Magneto-terahertz spectroscopy has resolved a narrow chiral transport
channel in a Dirac semimetal~\cite{Cheng2021}. Such measurements would
need to distinguish chiral charge relaxation from current relaxation.
Extracting \(F_\chi\) would require a calibrated axial drive with
independently tunable frequency and wave vector, and a measurement of the
vector current response odd in momentum.

In heavy-ion collisions, current relaxation competes with the decay of the
magnetic field and the expansion of the plasma. A finite axial density would
change the parity constraints, while chirality flipping would relax axial
charge and alter the long-wavelength CMW. An AVFD calculation with independent relaxation rates could
isolate the effect of magnetic mixing on charge separation. Our results show that slow currents can alter
anomalous transport even when their spectral splitting is too small to resolve.

\acknowledgments

We would like to thank Yu Tian and Hongbao Zhang for informative discussions that inspired this project.
We used AI tools to check analytical results, test numerical code, and edit the manuscript. We take full responsibility for its content.
This work was supported by the National Natural Science Foundation of
China (NSFC) under Grant No.~12375044.

\appendix

\section{Holographic calculations}
\label{app:numerics}
We give the radial equations used in section~\ref{sec:holography} and
explain how we extract the mode frequencies and retarded correlators.
At large density we derive the relation between magnetic drift and the
chiral response in the LR model.

\subsection{Backgrounds and longitudinal fluctuations}
\label{app:profiles}
Throughout the appendix \(r_h=\pi T=1\). Primes on radial profiles denote derivatives
with respect to \(\mathfrak r=r_h/r\). Here \(f=1-\mathfrak r^4\), with boundary at zero
and horizon at unity. We vary \(b_{\rm DBI}=b\) and \(b_{\rm CS}=\mathcal C b\)
independently to separate the terms in~\eqref{eq:ob2gapdecomposition}.

\smallskip\noindent\emph{Equilibrium profiles.}
The radial coefficient for a DBI determinant on~\eqref{eq:dbibackground} is
\begin{equation}
\mathcal K[\Phi,W;b_{\rm DBI}]
=\frac{\sqrt{1+b_{\rm DBI}^2\mathfrak r^4}}
{\mathfrak r\sqrt{1-\mathfrak r^4(\Phi')^2+f\mathfrak r^4(W')^2}} .
\label{eq:dbifactor}
\end{equation}
In the VA model \(\mathcal K_V=\mathcal K[\Phi,0;b_{\rm DBI}]\)
and \(\mathcal K_A=\mathcal K[0,W;0]\). In the LR model both chiralities
share \(\mathcal K_V=\mathcal K_A=\mathcal K[\Phi,W;b_{\rm DBI}]\).
At fixed vector density the first integrals are
\begin{equation}
-\mathcal K_V\Phi'=\hat\rho-b_{\rm CS}W,\qquad
f\mathcal K_A W'=b_{\rm CS}\Phi,\qquad \Phi(1)=W(0)=0 .
\label{eq:backgroundprofiles}
\end{equation}
Starting from the zero-field solution \(\Phi_0\) in~\eqref{eq:dbichargedbackground},
we solve the second equation for \(W=b_{\rm CS}W_1+O(b^3)\) and then the first
for \(\Phi\) through order \(b^2\). We evaluate the fluctuation equations
on these profiles.

\smallskip\noindent\emph{Radial momenta.}
For each DBI determinant let \(\bar F\) be its background field strength and
\(X\) the longitudinal perturbation of its gauge potential. At fixed metric
and magnetic field the radial fluxes to first order in \(X\) are
\begin{equation}
F(h)=\bar F+h\,\dd X,\qquad
(p_t,p_z)=\left.\frac{\dd}{\dd h}
\left[\mathcal K(h)\,\big(F_{\mathfrak r t}(h),\,f F_{\mathfrak r z}(h)\big)\right]\right|_{h=0}.
\label{eq:radialmomenta}
\end{equation}
The derivative also acts on \(\mathcal K\), with \(\Phi',W'\) in~\eqref{eq:dbifactor}
replaced by \(F_{\mathfrak r t}(h),F_{\mathfrak r z}(h)\). Since \(\bar F_{tz}=0\),
the \(F_{tz}^2\) term in the determinant does not enter this variation.
We restore the LR weight \(1/2\) when combining the chiral fluxes at the boundary.

\smallskip\noindent\emph{VA model.}
With \(e,e_5\) from~\eqref{eq:bulkelectric} and the fluxes~\eqref{eq:radialmomenta}, the radial equations are
\begin{equation}
\mathcal K_V\colvec{\delta V_t'}{\delta V_z'}
=\colvec{[1-\mathfrak r^4(\Phi')^2]p_{t,V}}{p_{z,V}/f},
\qquad
\mathcal K_A\colvec{\delta A_t'}{\delta A_z'}
=\colvec{p_{t,A}}{[f^{-1}+\mathfrak r^4(W')^2]p_{z,A}},
\label{eq:va-field}
\end{equation}
\begin{equation}
\begin{aligned}
\colvec{p_{t,V}'}{p_{z,V}'}&=\frac{\mathcal K_V e}{f}\colvec{k}{-\omega}
 +b_{\rm CS}\colvec{\delta A_z'}{\delta A_t'},&\quad
\omega p_{t,V}+kp_{z,V}&=b_{\rm CS}e_5,\\
\colvec{p_{t,A}'}{p_{z,A}'}&=\frac{\mathcal K_A e_5}{f}\colvec{k}{-\omega}
 +b_{\rm CS}\colvec{\delta V_z'}{\delta V_t'},&\quad
\omega p_{t,A}+kp_{z,A}&=b_{\rm CS}e .
\end{aligned}
\label{eq:va-flux}
\end{equation}

\smallskip\noindent\emph{LR model.}
The chiral perturbations \(X_\mu=\delta V_\mu+\varsigma\delta A_\mu\)
evolve independently. Each determinant contains both \(\Phi\) and
\(\varsigma W\), so the mixed terms in~\eqref{eq:radialmomenta} have opposite
signs for left (\(\varsigma=+1\)) and right (\(\varsigma=-1\)) chirality,
\begin{equation}
\mathcal K_V\colvec{X_t'}{X_z'}=
\begin{pmatrix}
1-\mathfrak r^4(\Phi')^2 & \varsigma\mathfrak r^4\Phi'W'\\
-\varsigma\mathfrak r^4\Phi'W' & f^{-1}+\mathfrak r^4(W')^2
\end{pmatrix}\colvec{p_t^\varsigma}{p_z^\varsigma}.
\label{eq:lr-field}
\end{equation}
Writing \(e_\varsigma=e+\varsigma e_5=kX_t+\omega X_z\), we obtain
\begin{equation}
\colvec{(p_t^\varsigma)'}{(p_z^\varsigma)'}
=\frac{\mathcal K_V e_\varsigma}{f}\colvec{k}{-\omega}
+\varsigma b_{\rm CS}\colvec{X_z'}{X_t'},\qquad
\omega p_t^\varsigma+kp_z^\varsigma=\varsigma b_{\rm CS}e_\varsigma .
\label{eq:lr-flux}
\end{equation}
Varying the radial gauge fields before fixing the gauge gives the constraints
in~\eqref{eq:va-flux} and~\eqref{eq:lr-flux}. Their radial derivatives vanish by
the evolution equations, so it suffices to impose them at the horizon.

\smallskip\noindent\emph{Boundary conditions.}
We factor \((1-\mathfrak r)^{-\ii\omega/4}\) out of the fields and fluxes.
The regular amplitudes at the horizon obey
\(X_t(1)=0\) and \(p_z(1)=\ii\omega\mathcal K(1)X_z(1)\).
The constraint fixes \(p_t(1)\) at nonzero frequency. In the VA model we
choose the two unit vectors for the spatial amplitudes. In the LR model we
normalize each chirality separately to \(X_z(1)=1\).

Since \(\mathfrak r\) increases inwards, the DBI boundary variation is
\(-p_t\,\delta a_t+p_z\,\delta a_z\) per determinant. Thus the matrices
in~\eqref{eq:ingoingcolumns} and~\eqref{eq:holographicresponse} have entries
\begin{equation}
\Pi^t_{Ij}=-[p_{t,I}^{(j)}]_{\rm ren},\qquad
\Pi^z_{Ij}=[p_{z,I}^{(j)}]_{\rm ren},\qquad I=V,A .
\label{eq:boundarymomenta}
\end{equation}
In the LR model the vector and axial fluxes are half the sum and half the
difference of the chiral fluxes, respectively. By~\eqref{eq:chiralcsidentity}
both CS actions add \(b_{\rm CS}(a_{5z}\,\delta a_t-a_{5t}\,\delta a_z)\)
to the integrand of~\eqref{eq:bulkboundarydictionary}, giving~\eqref{eq:bzcontact}.
With these signs, the constraints~\eqref{eq:va-flux} and~\eqref{eq:lr-flux}
reproduce the Ward identities underlying~\eqref{eq:fullphysicalresponse}.

\subsection{Quasinormal modes and retarded correlators}
\label{app:tests}
We use Chebyshev collocation and direct integration from the horizon
to solve~\eqref{eq:va-field}--\eqref{eq:lr-flux}. We check convergence by
varying the radial resolution.

\smallskip\noindent\emph{Source-free modes.}
Along a CMW branch \(\omega=O(k)\). With the spatial amplitudes fixed
at the horizon, the boundary electric amplitudes in~\eqref{eq:bulkelectric}
are also \(O(k)\). We insert the dispersion through \(k^3\) into
\eqref{eq:holoresponseprescription} at fixed field. The first three orders
of \(\det(\mathcal S/k)=0\) in the VA model or \(e_+^{(0)}/k=0\) in the LR model
give the speed, attenuation and \(A_3\) in succession.
For the VA model we check the collocation result by shooting at eleven
momenta in \(0.025\le k/k_c\le0.24\). Squaring the phase velocity removes
the large hydrodynamic contribution in~\eqref{eq:cubicdefinition},
\begin{equation}
\left(\frac{\operatorname{Re}\omega_+}{k}\right)^2-v^2
+\frac{(D-D_5)^2}{4}k^2=2v\Delta A_3^{\rm holo}k^2+O(k^4).
\label{eq:cmwfit}
\end{equation}
For the LR current modes we check~\eqref{eq:extractrate} by differentiating
\(e_+^{(0)}(\omega_{g,+}(k),k)=0\) twice at \(k=0\). To obtain the magnetic
shifts in figure~\ref{fig:ob2summary}, we vary the uniform mode equation~\eqref{eq:lrasymptoticscalar}
at fixed density, separately in \(b_{\rm DBI}^2\) and \(b_{\rm CS}^2\).
Projection onto the left null vector eliminates the variation of the mode profile.

\smallskip\noindent\emph{Prescribed sources.}
We restore the ingoing factor before reading off the boundary coefficients.
For a term \(\mathfrak r^2(a_\mu^{(2)}+\ell_\mu^{(2)}\log\mathfrak r)\),
minimal subtraction at scale \(\pi T\) leaves
\(2a_\mu^{(2)}+\ell_\mu^{(2)}\) in \(p_\mu\)~\cite{Bianchi2001,Skenderis2002}.
The relative sign in the responses follows from~\eqref{eq:boundarymomenta}.
For the VA model, expanding the inverse source matrix in~\eqref{eq:holographicresponse}
at a simple zero \(\omega_*\) of \(\det\mathcal S\) gives the density residue
\begin{equation}
\operatorname{Res}_{\omega_*}G=-k\left.
\frac{\boldsymbol\Pi^t\operatorname{adj}\mathcal S}{\partial_\omega\det\mathcal S}
\right|_{\omega_*}.
\label{eq:va-bulkresidue}
\end{equation}
For each LR solution the column below gives the induced densities and
currents and the row projects the sources onto that chirality. Combining
the two solutions gives
\begin{equation}
\boldsymbol G^R
=-\frac12\sum_{\varsigma=\pm1}
\frac{(-p_t^\varsigma,-\varsigma p_t^\varsigma,p_z^\varsigma,\varsigma p_z^\varsigma)^T
(k,\varsigma k,\omega,\varsigma\omega)}{e_\varsigma^{(0)}}-P_{\rm BZ}.
\label{eq:lrfullphysicalresponse}
\end{equation}
Here the fluxes are renormalized boundary values. In the order specified after
\eqref{eq:linearresponseconvention}, the Bardeen--Zumino terms~\eqref{eq:bzcontact}
give \((P_{\rm BZ})_{14}=-(P_{\rm BZ})_{32}=b_{\rm CS}\), with all other entries zero.
The constraint in~\eqref{eq:lr-flux} then gives the Ward identities~\eqref{eq:linearwardVA}.
For a simple pole only the singular term contributes to the residue,
with \(e_\varsigma^{(0)}\) replaced by \(\partial_\omega e_\varsigma^{(0)}\).

\smallskip\noindent\emph{Transport response.}
To isolate magnetic mixing we first remove polarization, then undo charge
redistribution. For the LR current \((J^z+\varsigma J_5^z)/\sqrt2\), adding
\(\ii\omega c\) to the physical conductivity removes the contribution
of~\eqref{eq:analyticpolarization}. We denote the result by \(\sigma_\varsigma\).
Eliminating the density via~\eqref{eq:sourcedcontinuity} gives
\begin{equation}
\sigma_{{\rm tr},\varsigma}
=\frac{\sigma_\varsigma(-\ii\omega+\ii\varsigma vk)-b_{\rm CS}^2/\chi}
{-\ii\omega-\ii\varsigma vk-k^2\sigma_\varsigma/\chi}.
\label{eq:lrtransientresponsematch}
\end{equation}
In the physical response, the term \(k^2\sigma_{{\rm tr},\varsigma}/\chi\)
in the denominator shifts the current pole only at order \(k^2\). Its residue
already acquires the factor
\((\omega+\varsigma vk)/(\omega-\varsigma vk)=1+2\ii\varsigma vk/\Gamma+O(k^2)\)
at the pole. Using that residue directly would give
\(\eta_{\rm pair}-1/(\chi\Gamma)\).

We integrate the LR equations and their momentum derivatives from the horizon
and differentiate~\eqref{eq:lrtransientresponsematch} at \(k=0\).
For~\eqref{eq:app-projection} we average \((\Gamma-\ii\omega)^2\mathcal M\)
and \((\Gamma-\ii\omega)\mathcal M\) on \(|\omega+\ii\Gamma|=0.14\Gamma\).
Each average selects the constant Laurent coefficient of its integrand.
After subtracting the pole terms, the mean on \(|\omega|=0.25\Gamma\)
gives \(\lambda\) in~\eqref{eq:LRregularlimit}. We use 24 equally spaced
angles on each circle.

In the VA model we recover \(G\) from the spatial block of~\eqref{eq:fullphysicalresponse}.
Using \(G_{\rm sub}=G+k^2\operatorname{diag}(c,c_5)\) from~\eqref{eq:analyticpolarization},
we invert~\eqref{eq:reduceddensityresponse} to obtain
\begin{equation}
k^2\boldsymbol\sigma_{\rm tr}
=-\ii\omega\left[\boldsymbol\chi(G_{\rm sub}+\boldsymbol\chi)^{-1}\boldsymbol\chi
-\boldsymbol\chi\right]-\ii kb_{\rm CS}\begin{pmatrix}0&1\\1&0\end{pmatrix}.
\label{eq:vaextractioninverse}
\end{equation}
We average the mixed entries and extrapolate the pole-subtracted
quantity in~\eqref{eq:regularmixedlimit} linearly in \(k^2\) using
\(k=0.003,0.009,0.017,0.027\). We fit a quadratic in \(-\ii\omega\) with real coefficients at
\(\omega/\Gamma=0.08+0.025\ii,\,0.23+0.04\ii,\,0.47+0.06\ii\).
Its intercept gives \(\lambda\).

For figure~\ref{fig:matrixresponse}(a,b) we instead take the part of the
physical correlator odd in \(k\) at fixed real frequency. In both models we
extrapolate~\eqref{eq:normalizedchiralresponse} through \(k^4\) using
\(|k|=0.0015,0.003,0.0045,0.006\).

\smallskip\noindent\emph{Polarization and static gradients.}
At \(B=0\) write \(\mathcal K_0=\mathcal K_V|_{B=0}=S/\mathfrak r\), where
\(S=\sqrt{1+\hat\rho^2\mathfrak r^6}\). We expand the ratio of radial flux
to electric field in~\eqref{eq:chargedfluctuationphysical} to first order in frequency.
Subtracting the boundary logarithm and the current pole gives
\begin{equation}
c=\frac{\Xi}{\Gamma^2}-\int_0^1\left(\frac{\sigma^2/\mathcal K_0-\mathcal K_0}{f}
+\frac1{\mathfrak r}\right)\dd\mathfrak r .
\label{eq:app-optical}
\end{equation}
At nonzero field we determine \(c\) from~\eqref{eq:homogeneousfit}.
For the static slope in~\eqref{eq:staticsubtraction}, let \(T_k\) be the
temporal solution with \(T_k(0)=1\), \(T_k(1)=0\) and radial flux \(p_{t,k}\).
The constraint fixes the spatial flux. For a VA vector source it gives
\(p_{z,A}=b_{\rm CS}T_k\).
Subtracting the equations at \(k\) and zero momentum gives
\((T_0p_{t,k}-T_kp_{t,0})'=k^2\mathcal K_V T_0T_k/f\).
Integration and subtraction of the boundary logarithm yield
\begin{equation}
\left.\partial_{k^2}[-G^R_{J^0J^0}(0,k)]\right|_{k=0}
=\int_0^1\dd\mathfrak r\,\left(\frac{\mathcal K_V}{f}T_0^2-\frac1{\mathfrak r}\right)=\chi_2+c .
\label{eq:staticwronskian}
\end{equation}
In the VA axial channel use \(\mathcal K_A\) and the axial profile \(T_{5,k}\).
By~\eqref{eq:va-field} and~\eqref{eq:va-flux}, the static axial flux
\(p_{t,A}=\mathcal K_A T_{5,0}'\) satisfies the zero-frequency equation
for a uniform vector perturbation. Evaluating the conserved flux
\(\operatorname{Im}(\delta V_z^*p_{z,V})/\omega\) at the horizon thus gives
\(\sigma=\mathcal K_V(1)[p_{t,A}(1)/p_{t,A}(0)]^2\).
Exchanging channels gives \(\sigma_5\). This determines both diffusivities
on the same grid as the VA modes in~\eqref{eq:cmwfit}.

Including the static gradients~\eqref{eq:intrinsicgrad} replaces \(\boldsymbol\chi\)
by \(\boldsymbol\chi(k)\) in~\eqref{eq:vaextractioninverse}. At fixed \(G\),
reassigning polarization leaves \(G_{\rm sub}+\boldsymbol\chi(k)\) unchanged.
For \(c\to c+\delta c\) and \(c_5\to c_5+\delta c_5\),
\eqref{eq:staticsubtraction} and~\eqref{eq:vaextractioninverse} give
\begin{equation}
\boldsymbol\chi(k)\longrightarrow\boldsymbol\chi(k)-k^2\operatorname{diag}(\delta c,\delta c_5),
\qquad \lambda\longrightarrow\lambda+\frac{\delta c}{\chi}+\frac{\delta c_5}{\chi_5}.
\label{eq:splitshift}
\end{equation}
The diagonal transport conductivities shift by
\(\ii\omega\,\operatorname{diag}(\delta c,\delta c_5)\).
The diagonal and static shifts each add \(v\delta\lambda/2\) to \(A_3\),
cancelling the mixed term.

\smallskip\noindent\emph{Finite-frequency check.}
At \(\hat\rho=100\), the shift~\eqref{eq:distinguishregular} increases the error in
\(\mathcal M\) but slightly reduces the maximum relative error in \(G^R_{J^zJ_5^z}\)
at \(k=0.009\) over \(0.03\leq\omega/\Gamma\leq0.7\).
To trace this difference to the diagonal response, we extract the coefficient
\(c_2\) of \(\omega^2\) in~\eqref{eq:homogeneousfit} by averaging its left side
divided by \(\omega^2\) at 32 equally spaced angles on \(|\omega|=0.25\Gamma\).
The omitted contribution \(-2\ii c_2\omega^2/\chi\) in~\eqref{eq:hydrochiralbaseline}
and the shift \(-\omega\delta\mathcal M\) have imaginary parts of the same
sign. The shift thus compensates for part of the missing diagonal response.
Restoring \(c_2\omega^2\) in both channels without refitting gives the
smaller error for the original \(\lambda\).

\smallskip\noindent\emph{Stability at finite momentum.}
In the VA model we add the squared amplitude of the relaxing current
in~\eqref{eq:physicalcurrentforcing} divided by \(2\Xi\) to the density free energy.
For positive susceptibilities, \(\Xi,\sigma_5>0\) and \(\kappa\geq0\),
completing the square in the axial force gives the sufficient condition
\begin{equation}
\gamma(k)\geq\frac{\eta^2b_{\rm CS}^2\Xi}{\sigma_5}k^2 .
\label{eq:positivitydomain}
\end{equation}
The LR rate~\eqref{eq:spatialrateexpansion} satisfies this bound with
\((\eta,\sigma_5)\) replaced by \((\eta_{\rm pair},\kappa)\) over the range studied.
For the VA model we preserve the measured \(k^2\) term and enforce the bound with
\begin{equation}
\gamma(k)=\frac{\eta^2b_{\rm CS}^2\Xi}{\sigma_5}k^2+
\frac{\Gamma}{1+\ell^2k^2},\qquad
\ell^2=\frac1\Gamma\left[\frac{\eta^2b_{\rm CS}^2\Xi}{\sigma_5}
-\frac12\gamma''(0)\right].
\label{eq:positivegradientcompletion}
\end{equation}
Truncating at \(k^2\) barely changes the results in figures~\ref{fig:anomaloussplitting} and~\ref{fig:matrixresponse}.

\subsection{Large-density expansion}
\label{app:asymptotics}
We resolve the slow pole by taking \(Q=\hat\rho^{1/3}\) large at fixed
\(\omega Q\). We first determine its position and residue at zero field,
then compute the drift and the change in damping to first and second
order in the field, respectively.

\smallskip\noindent\emph{The slow pole.}
At \(b=k=0\) let \(X=\delta V_z\) in~\eqref{eq:chargedfluctuationphysical}.
We normalize \(X\) to unity at the horizon after removing the ingoing
phase \(\exp[\ii\omega\int_0^{\mathfrak r}\dd t/f(t)]\), as in~\eqref{eq:dbigapasymptotic}.
The spatial flux~\eqref{eq:radialmomenta} is \(P=f\mathcal K_0 X'\).
With \(\sigma=\mathcal K_0(1)\), the ingoing condition fixes the horizon
value of \(\mathcal R=\ii\omega\sigma X/P\). The radial equations give
\begin{equation}
P'=-\omega^2 \mathcal K_0X/f,\qquad
f\mathcal R'=\ii\omega\left(\frac{\sigma}{\mathcal K_0}-\frac{\mathcal K_0}{\sigma}\mathcal R^2\right),
\qquad \mathcal R(1)=1 .
\label{eq:regularFlux}
\end{equation}
In the boundary region \(q=Q\mathfrak r=O(1)\) the flux is nearly constant,
so \(X\) is linear in \(j(\mathfrak r)=\int_0^{\mathfrak r}\dd t/\mathcal K_0(t)\).
Writing \(j_h=j(1)\) and integrating~\eqref{eq:zerobstaticinputs} by parts gives
\begin{equation}
\bar\mu=\hat\rho j_h=c_0Q-1+O(Q^{-6}),\qquad
\chi^{-1}=\int_0^{j_h}\frac{\dd j}{S^2},\qquad 3D=1+\sigma j_h .
\label{eq:largedensityinputs}
\end{equation}
The first approximation to~\eqref{eq:regularFlux} is
\(\mathcal R=1-\ii\omega\sigma(j_h-j)\).
The correction integrates to \(O(Q^{-2})\) from the horizon to
\(\mathfrak r=Q^{-2}\) since \(\mathcal K_0(j_h-j)/f\) remains bounded.
The boundary logarithm in \(P\) is integrable in the equation for \(X\).
For bounded \(\omega Q\) we obtain
\begin{equation}
\frac{\ii\omega\sigma X(0)}{P_*}=1-\ii\omega\sigma j_h+O(Q^{-2}),
\qquad P_*=P(Q^{-2}).
\label{eq:boundaryregionmatching}
\end{equation}
The source vanishes at the frequency~\eqref{eq:dbilargedensity}. To compute
the residue we differentiate~\eqref{eq:regularFlux} at that pole before taking
the boundary limit. Using the pole normalization~\eqref{eq:conductivitypoleweights} gives
\begin{equation}
\big(P^2\partial_{\ii\omega}\mathcal R\big)'=\frac{P^2}{\Gamma}\mathcal R',
\qquad
\left.\partial_{\ii\omega}\mathcal R\right|_{\mathfrak r=0}=-\frac{\sigma}{\Xi}.
\label{eq:residuevariation}
\end{equation}
Integrating~\eqref{eq:residuevariation} by parts against \(1-\mathcal R\)
and using~\eqref{eq:currentweightdefinition} yields
\begin{equation}
\kappa=\frac{2\Xi}{\sigma P(0)^2}\int_0^1\!\frac{\mathcal K_0P^2\mathcal R(1-\mathcal R)}{f}\dd\mathfrak r,
\qquad
\lim_{Q\to\infty}\frac{\kappa}{\sigma\Gamma^2}
=2\int_0^1\!\frac{\mathfrak r(1-\mathfrak r)}{f}\dd\mathfrak r
=\frac{\pi-\log 4}{4}.
\label{eq:app-kappa}
\end{equation}
Here \(P/P(0)\to1\) and \((1-\mathcal R)/\Gamma\to1/\mathfrak r-1\)
in the interior. The horizon singularity is integrable for \(\Gamma<2\).

\smallskip\noindent\emph{Drift and response from one radial integral.}
For \(X=e_+/\omega\), the left-handed constraint~\eqref{eq:lr-flux} gives
\(p_t^+=b_{\rm CS}X-(k/\omega)p_z^+\). We eliminate \(p_t^+\) and expand
about \(b=k=0\) at fixed \(\omega\ne0\).

For the mixed DBI term in~\eqref{eq:lr-field}, \eqref{eq:backgroundprofiles} gives
\(\mathfrak r^4\Phi_0' W_1'=-(1-S^{-2})(j_h-j)/f\).
Let \(\partial_\xi\) extract the coefficient of \(\xi=b_{\rm CS}k/\omega\).
We multiply the equation for \(\partial_\xi X'\) by \(P\) and subtract \(X\) times
the equation for \(\partial_\xi(p_z^+)'\). By~\eqref{eq:regularFlux} the variations form a total
derivative. The ingoing condition cancels the horizon term, giving
\begin{equation}
\left[P\partial_\xi X-X\partial_\xi p_z^+\right]_{\mathfrak r=0}
=I[X]\equiv2\int_0^{j_h}\!
\left[(1-S^{-2})(j_h-j)\frac{P}{f}-\frac X{S^2}\right]P\,\dd j .
\label{eq:app-wronskian}
\end{equation}
The two terms give the induced DBI and direct CS contributions in
figure~\ref{fig:anomaloussplitting}(b). At a QNM only the source variation survives.
Differentiating~\eqref{eq:holoresponseprescription} and using~\eqref{eq:residuevariation}
gives the drift. At fixed unit source only the current varies.
With the normalization of~\eqref{eq:lrfullphysicalresponse} we find
\begin{equation}
\lim_{b\to0}\frac{u(B)}{\mathcal C b}
=\left.\frac{\Xi I[X]}{P(0)^2}\right|_{X(0)=0},
\qquad
\omega\mathcal G=\left.I[X]\right|_{X(0)=1},\qquad
\mathcal G=\lim_{b\to0}\lim_{k\to0}\frac{G^R_{J^zJ_5^z}}{\mathcal C b k}.
\label{eq:app-drift}
\end{equation}
At large density the boundary region dominates. There \(f\) approaches
unity and \(X\) is linear in \(j\) with slope \(P_*\).
The terms proportional to \(j/S^2\) in~\eqref{eq:app-wronskian} cancel.
Using~\eqref{eq:largedensityinputs} gives
\begin{equation}
I[X]=P_*^2(j_h^2-2j_h/\chi)-2P_* X(0)/\chi+O(Q^{-2}).
\label{eq:app-overlap}
\end{equation}
The error follows by integrating~\eqref{eq:regularFlux} from
\(\mathfrak r=Q^{-2}\) to \(1/2\). The fractional change in flux is
\(O(Q^{-2}+\mathfrak r^4)\). The remaining region contributes only
at \(O(Q^{-2})\) since \(\Phi_0/(Qf)\le1/q\). At the pole we may therefore
use \(P(0)=P_*\) to this order. Equations~\eqref{eq:app-kappa}
and~\eqref{eq:app-overlap} then give \(u/v=\chi j_h-2+O(Q^{-2})\),
which yields~\eqref{eq:drift-ratio}. For a unit source at fixed
\(y=\omega/\Gamma\), we instead insert the flux from~\eqref{eq:boundaryregionmatching}
and find
\begin{equation}
\frac{\mathcal G}{-2\ii D}=\frac{1}{1-\ii y}
-\frac{\ii y}{2(1-\ii y)^2}\left(1-\frac{3}{c_0Q}\right)+O(Q^{-2}).
\label{eq:app-spectrum}
\end{equation}
For real \(y\), the real part gives~\eqref{eq:lr-full-scaling}
by~\eqref{eq:normalizedchiralresponse}. The weak-field limit in~\eqref{eq:app-drift}
removes the \(v^2/\omega\) term in~\eqref{eq:hydrochiralbaseline} before
we expand at small frequency. For a unit source, \(X\to1\) and
\(P/(\ii\omega\sigma)\to1\) in the interior, so~\eqref{eq:app-wronskian}
gives \(\mathcal G(0)=-2\ii D\). The apparent singularity at zero is removable.
On \(|y|=1/2\) the leading source factor \(1-\ii y\) in~\eqref{eq:boundaryregionmatching}
is bounded away from zero. The estimates above are uniform there, so
Cauchy's formula gives \(O(Q^{-2})\) accuracy for each fixed Taylor
coefficient in~\eqref{eq:app-spectrum}.

Figure~\ref{fig:lr-cancellation}(b) compares \(a_2\) from the driven
response with \(A_3\) from the source-free CMW. In the weak-field limit,
the slope of the real part in~\eqref{eq:hydrochiralbaseline} and the cubic
coefficient~\eqref{eq:LR-cubic} both depend on \(\mathcal M(0)\).
Eliminating it with~\eqref{eq:LR-laurent} in our polarization convention gives
\begin{equation}
\frac{A_3}{v}
=\partial_\omega\operatorname{Re}\mathcal G(0)-\frac{\Xi/\Gamma^2+\chi_2}{\chi}
\quad\Rightarrow\quad
\frac{\Gamma A_3}{Dv}=a_2+O(Q^{-2})
=\frac{3}{c_0Q}+O(Q^{-2}).
\label{eq:app-cubic-asym}
\end{equation}
In units of \(D/\Gamma\) the slope of \(\operatorname{Re}\mathcal G\)
is \(1+3/(c_0Q)+O(Q^{-2})\). The pole weight cancels the leading unity.
Both terms in~\eqref{eq:app-optical} equal \(\sigma^2j_h+O(Q^2)\), while
\eqref{eq:staticwronskian} grows only logarithmically. Hence
\(\Gamma\chi_2/\sigma=O(Q^{-2})\).

\smallskip\noindent\emph{Magnetic shift of the gap.}
At zero momentum the constraints in~\eqref{eq:va-flux} and~\eqref{eq:lr-flux}
eliminate the temporal fluctuations. For the VA vector mode and either LR
chirality the spatial component \(X\) obeys
\begin{equation}
(pX')'+\left(\omega^2\mathcal K_V/f-U\right)X=0,\qquad
p_{\rm VA}=f\mathcal K_V,\qquad
p_{\rm LR}=\frac{f\mathcal K_V}{1+f\mathfrak r^4(W')^2}.
\label{eq:lrasymptoticscalar}
\end{equation}
Through second order in the field the potentials are
\begin{equation}
U_{\rm VA}=b_{\rm CS}^2\mathfrak r,\qquad
U_{\rm LR}=b_{\rm CS}^2\left\{\frac{\mathfrak r}{S^3}
+\left[(1-S^{-2})(j_h-j)\right]'\right\}.
\label{eq:mag-potentials}
\end{equation}
Eliminating the temporal flux in~\eqref{eq:lr-field} and differentiating the mixed DBI term
gives the derivative in \(U_{\rm LR}\). The \(X'\) term cancels against the CS term in~\eqref{eq:lr-flux}.

In the field expansion let \(\delta\) select the coefficient of \(b_{\rm DBI}^2\)
or \(b_{\rm CS}^2\) at fixed density. With \(\delta p=f\mathcal K_0d_p\)
and \(\delta\mathcal K_V=\mathcal K_0d_E\), the Wronskian at the unperturbed pole gives
\begin{equation}
\delta\Gamma=\frac{\Gamma\Xi}{P(0)^2}\int_0^1\!
\left\{-d_p'PX+\left[\frac{\Gamma^2\mathcal K_0}{f}(d_E-d_p)+\delta U\right]X^2\right\}\dd\mathfrak r .
\label{eq:densitymatchingvariation}
\end{equation}
The horizon singularity cancels because \(d_E-d_p=O(f)\).
In the boundary region the flux approaches \(Q^2/c_0\) and the mode profile
approaches \(Z(q)=Q^2j(\mathfrak r)/c_0\). For the direct magnetic shift
\(\delta U=0\). In both models~\eqref{eq:dbifactor} then gives
\(d_E=d_p=\mathfrak r^4/(2S^2)\).

The VA anomaly probes the interior, where \(X\) tends to unity.
The shift of \(\Phi\) in~\eqref{eq:backgroundprofiles} and the CS potential in~\eqref{eq:mag-potentials}
give the two anomaly contributions in~\eqref{eq:magneticdensitypowers}, with
\begin{equation}
d_E=d_p=-\frac{\hat\rho\,\mathfrak r^6 W_1}{S^2},
\qquad W_1'\longrightarrow\frac{1-\mathfrak r}{f},
\qquad\delta U=\mathfrak r .
\label{eq:va-interior}
\end{equation}
In the LR model the anomaly probes the boundary region.
The leading profiles follow by integrating~\eqref{eq:backgroundprofiles} at fixed \(q\),
with the boundary conditions of section~\ref{sec:dbimodels},
\begin{equation}
\frac{\Phi_0}{Q}\longrightarrow c_0(1-Z),
\qquad Q W_1\longrightarrow c_0^2(Z-Z^2/2).
\label{eq:lr-profiles}
\end{equation}
Eliminating \(\Phi'\) at fixed density via~\eqref{eq:backgroundprofiles} gives a factor
\([1+f\mathfrak r^4(W')^2]^{-1/2}\) in \(\mathcal K_V\).
The denominator in~\eqref{eq:lrasymptoticscalar} changes the exponent to \(-3/2\) in \(p_{\rm LR}\), giving
\[
d_p=-\frac{\hat\rho\,\mathfrak r^6 W_1}{S^2}
-\frac32 f\mathfrak r^4(W_1')^2 .
\]
Using~\eqref{eq:lr-profiles} here and in~\eqref{eq:mag-potentials} gives
\begin{equation}
Q^4 d_p\to-\frac{c_0^2q^6}{S^2}(3/2-2Z+Z^2),\qquad
Q\delta U\to\frac q{S^3}+c_0\partial_q\big[(1-S^{-2})(1-Z)\big].
\label{eq:lrasymptoticvariations}
\end{equation}
The \(q/S^3\) term comes directly from the CS coupling. The \(d_E-d_p\) term is subleading.
Integrating the first term in~\eqref{eq:densitymatchingvariation} by parts gives \(c_0/2\) at the endpoint.
The terms linear in \(Z\) cancel, leaving
\begin{equation}
\lim_{Q\to\infty}Q^5\gamma_{\rm anom}^{\rm LR}
=\frac{c_0}{2}+\int_0^\infty\frac{q\,\dd q}{S}
\left(Z^2-\frac{3q^6}{2S^2}\right)=\frac{c_0}{2}-\frac{2c_0}{3}=-\frac{c_0}{6}.
\label{eq:lrasymptoticanomalyamplitude}
\end{equation}
Changing variables to \(Z\) gives \(c_0/3\) for the first integral. The second gives
\(-c_0\) by parts using~\eqref{eq:largedensityinputs}. Their sum outweighs the endpoint term, giving~\eqref{eq:lrmagneticdensitypowers}.

\bibliographystyle{JHEP}
\bibliography{references}
\end{document}